\documentclass[aps,prd,onecolumn,notitlepage,nofootinbib,superscriptaddress]{revtex4-2}
\usepackage{amsmath,amssymb}
\usepackage{graphicx}
\usepackage{tikz}
\usepackage[colorlinks=true,linkcolor=blue,citecolor=blue,urlcolor=blue]{hyperref}

\begin{document}

\title{Asymptotic freedom in covariant loop quantum gravity}

\author{Muxin Han}
\email{hanm(At)fau.edu}
\affiliation{Department of Physics, Florida Atlantic University, 777 Glades Road, Boca Raton, FL 33431, USA}
\affiliation{Institut f\"ur Quantengravitation, Universit\"at Erlangen-N\"urnberg, Staudtstr. 7/B2, 91058 Erlangen, Germany}

\begin{abstract}
Covariant loop quantum gravity has a candidate ultraviolet fixed point, at which arbitrarily many copies of every face of a spin foam condense at small spin. We ask which continuum theory emerges from this fixed point. On a hypercubic lattice the answer is SU(2) Yang--Mills theory in four dimensions. A cutoff on the number and the spins of the copies sets the bare coupling: the larger the cutoff, the weaker the coupling. The coupling then grows with the length, with the one-loop coefficient of SU(2) Yang--Mills theory. The theory is thus asymptotically free. For weak fields the Lorentz boosts of the spin foam do not propagate, and the Barbero--Immirzi parameter drops out of the continuum limit. We argue that the spin-foam amplitude belongs to the universality class of SU(2) Yang--Mills theory whenever every face carries many copies and the fugacity, i.e., the weight per copy, is not too large. For fugacities close to a special value, where the copies condense at spin $1/2$, we obtain this continuum limit from a renormalization-group analysis. For other fugacities in this range the spin foam reduces to the same weakly coupled lattice gauge theory, and we expect the same limit by universality. The spin foam is Lorentzian, the emergent Yang--Mills theory Euclidean.
\end{abstract}

\maketitle

\section{Introduction}
\label{sec:intro}
Spin foams, also called covariant loop quantum gravity, are a path-integral approach to four-dimensional Lorentzian quantum gravity \cite{Perez:2012wv,Engle:2007wy,Freidel:2007py}. A spin-foam amplitude is defined on a two-complex, a discretization of spacetime made of faces, edges and vertices. The faces carry SU(2) spins, which are quanta of area. The edges carry holonomies of the Lorentz group. The amplitude depends on the chosen two-complex. Summing over two-complexes does not remove this ambiguity, because each of them may enter the sum with a weight of its own. The theory then has infinitely many free parameters, like a nonrenormalizable field theory. A central open question is whether spin foams have a continuum limit that removes this ambiguity, and which theory this limit describes \cite{Dittrich:2014ala,Bahr:2012qj,Bahr:2016hwc}.

Stacks were introduced in \cite{Han:2026hyq} to organize the sum over two-complexes. One starts from a root complex, in which no two faces share the same boundary. Each face is then replaced by a stack, which consists of one or more copies of the face. We call the copies strands; each has its own spin $k/2$, $k=1,2,\dots$. Geometrically, a stack divides the area dual to a face into more and more quanta, while the edges and vertices stay as they are. The strands are treated as indistinguishable, because their permutations can be viewed as part of the gauge redundancy associated with diffeomorphisms \cite{Han:2026hyq}. A stack is therefore a gas of bosons. Two parameters control it: a fugacity $\lambda$ per strand, and a cutoff $A$ on the sum of $k(k+2)$ over the strands, which we call the total Casimir of the stack. We take both to be the same on all faces. The stack amplitude thus sums over a whole family of complexes at once. Besides $\lambda$ and $A$, only the weights of the different root complexes remain free.

What happens when the cutoff is removed? For $A\to\infty$ on a fixed root complex with simply connected interior, the gas condenses \cite{Han:2026hyq}. The strands settle in a spin that is small unless the fugacity is small. The boost parts of the Lorentz holonomies freeze, and the SU(2) holonomy $U_f$ around every internal face $f$ is forced to be $1$ or $-1$. At leading order in $1/A$ and for a given boundary, the infinitely many weights then reduce to finitely many coefficients. The condensed spin sets the typical area, which is then small. For these reasons \cite{Han:2026hyq} proposed the limit as an ultraviolet fixed point of covariant loop quantum gravity. The theory at this point is a lattice gauge theory of $\mathbb Z_2$, the centre of SU(2) \cite{Han:Z2}. It has no continuous degrees of freedom, and for suitable cutoffs it is topological at a special fugacity \cite{Han:Z2}. Corrections of relative order $1/A$ make bulk degrees of freedom propagate. Which of them drive the flow towards the infrared was left open in \cite{Han:2026hyq}.

In lattice field theory, a continuum limit is a renormalized trajectory that leaves an ultraviolet fixed point along a relevant direction \cite{Wilson:1973jj}. Here we ask which continuum theory lives on the trajectory that leaves the fixed point of the stacks. We study this question on periodic hypercubic lattices. The answer is SU(2) Yang--Mills theory. The perturbation that drives the flow is the Yang--Mills coupling. Its bare value $g_0$, at the scale of the lattice spacing, is given by $g_0^2\simeq12/A$. The coupling is marginally relevant: it grows slowly with the length, as asymptotic freedom requires \cite{Gross:1973id,Politzer:1973fx}. We argue that no fine tuning is needed for this: it is enough that every face carries many strands and that the fugacity is not too large.

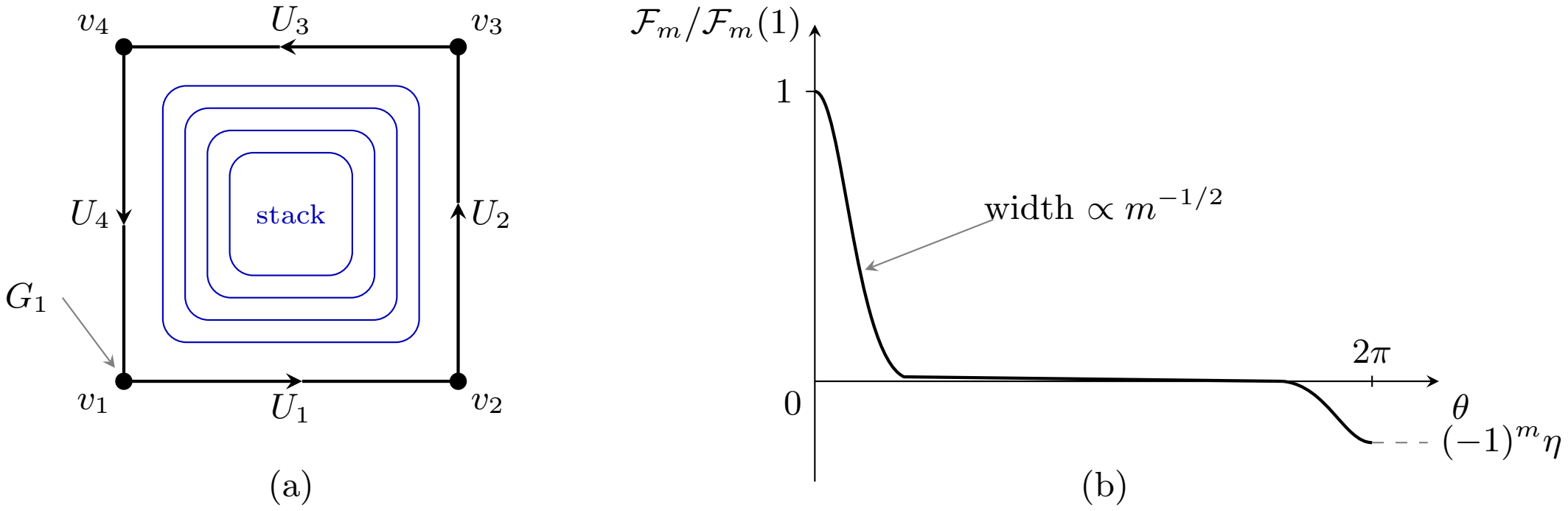
\begin{figure}[t]
\centering
\begin{tikzpicture}[scale=1.0,>=stealth]
\begin{scope}
\draw[thick,->] (0,0) -- (1.6,0); \draw[thick] (1.6,0) -- (3,0);
\draw[thick,->] (3,0) -- (3,1.6); \draw[thick] (3,1.6) -- (3,3);
\draw[thick,->] (3,3) -- (1.4,3); \draw[thick] (1.4,3) -- (0,3);
\draw[thick,->] (0,3) -- (0,1.4); \draw[thick] (0,1.4) -- (0,0);
\node[below] at (1.5,0) {$U_1$}; \node[right] at (3,1.5) {$U_2$};
\node[above] at (1.5,3) {$U_3$}; \node[left] at (0,1.5) {$U_4$};
\foreach \p/\lab/\pos in {(0,0)/v_1/below left,(3,0)/v_2/below right,(3,3)/v_3/above right,(0,3)/v_4/above left}
  {\fill \p circle (2.2pt); \node[\pos] at \p {$\lab$};}
\draw[blue!70!black,rounded corners=6pt] (0.35,0.35) rectangle (2.65,2.65);
\draw[blue!70!black,rounded corners=6pt] (0.55,0.55) rectangle (2.45,2.45);
\draw[blue!70!black,rounded corners=6pt] (0.75,0.75) rectangle (2.25,2.25);
\draw[blue!70!black,rounded corners=6pt] (0.95,0.95) rectangle (2.05,2.05);
\node[blue!70!black] at (1.5,1.5) {\scriptsize stack};
\draw[->,gray] (-0.55,0.75) node[left,black]{\small $G_1$} -- (-0.08,0.12);
\node at (1.5,-0.95) {(a)};
\end{scope}
\begin{scope}[xshift=6.2cm]
\draw[->] (0,0) -- (5.6,0) node[below right] {$\theta$};
\draw[->] (0,-0.9) -- (0,3.2) node[left] {$\mathcal F_m/\mathcal F_m(1)$};
\draw (0,2.6) -- (-0.08,2.6) node[left] {\small $1$};
\draw (5,0.05) -- (5,-0.05); \node[above] at (5,0.05) {\small $2\pi$};
\node[below left] at (0,0.02) {\small $0$};
\draw[thick] (0,2.6) .. controls (0.25,2.6) and (0.35,0.25) .. (0.8,0.04) -- (4.2,0.0);
\draw[thick] (4.2,0.0) .. controls (4.6,-0.04) and (4.75,-0.55) .. (5,-0.55);
\draw[dashed,gray] (5,-0.55) -- (5.5,-0.55) node[right,black] {\small $(-1)^m\eta$};
\node[align=left] at (2.6,1.6) {\small width $\propto m^{-1/2}$};
\draw[->,gray] (1.6,1.45) -- (0.45,1.0);
\node at (2.6,-0.95) {(b)};
\end{scope}
\end{tikzpicture}
\caption{(a) One face $f$ with vertices $v_1,\dots,v_4$, oriented link transports $U_1,\dots,U_4\in SU(2)$, and a stack of strands (closed loops). Each strand passes the four corners, where the corner elements $G_j\in SL(2,\mathbb C)$ act; $G_j$ relates the boosts of the two link ends of $f$ at $v_j$. (b) Schematic plaquette weight $\mathcal F_m(U)/\mathcal F_m(1)$ at trivial boosts, as a function of the rotation angle $\theta$ of the holonomy $U$ ($U=1$ at $\theta=0$, $U=-1$ at $\theta=2\pi$). Here $3m+1$ is the cap on the total Casimir $\sum_kk(k+2)n_k$ of a stack with $n_k$ strands of spin $k/2$, the strand fugacity is $\lambda>\frac38(\frac32)^{1/5}$, and $m$ is large. The weight has a Wilson peak of width $\propto m^{-1/2}$ at $U=1$ and a flipped peak of relative height $(-1)^m\eta(\lambda)$ at $U=-1$, with $\eta$ defined in (\ref{eq:flip}); in between it is exponentially small.}
\label{fig:face}
\end{figure}

The mechanism is the collective response of many strands to the Yang--Mills field strength. On the lattice the field strength on a face is measured by the rotation angle $\theta$ of the holonomy around the face. A strand of spin $k/2$ resists a small field strength in proportion to its Casimir: its weight is reduced by the factor $e^{-k(k+2)\theta^2/24}$. The strands of a stack [Fig.~\ref{fig:face}(a)] nearly fill the cutoff, so together they give $e^{-A\theta^2/24}$, whatever their spins are. This is the small-angle form of Wilson's plaquette weight \cite{Wilson:1974sk}, $e^{-\beta\theta^2/8}$, with $\beta=4/g_0^2\simeq A/3$. A large cutoff is thus a weak coupling. The fugacity decides which spins fill the stack. For $\lambda\gtrsim0.41$ the strands condense in spin $\frac12$, for smaller $\lambda$ in higher spins \cite{Han:2026hyq}, and if $\lambda$ decreases fast enough with $A$ many spins share the stack.

The Lorentz boosts do not change this picture for weak fields. In a spin foam the simplicity constraint makes a boost act on a strand as a rotation, by $\gamma$ times its rapidity. Here $\gamma$ is the Barbero--Immirzi parameter, a free parameter of the model. The gauge field absorbs this rotation. Each strand carries a unitary representation of the Lorentz group, and the amplitude projects it onto its lowest SU(2) spin, $k/2$. This projection damps the boost by a Gaussian factor. Many strands together lock the boosts at each lattice site, so that they do not propagate.

The $\mathbb Z_2$ gauge theory and Yang--Mills theory are two limits of the same amplitude. In the first limit $A\to\infty$ at a fixed number of lattice sites. Then $g_0\to0$, the SU(2) fluctuations around $U_f=\pm1$ freeze, and only the $\mathbb Z_2$ theory remains, up to flat holonomies around the periodic directions. In the second limit the box grows together with $A$, its side roughly like $e^{\pi^2A/11}$ in lattice units. The coupling then grows over an exponentially long range of lengths, which compensates its small bare value, and the limit is a gauge theory with a running coupling. At finite $A$ the $\mathbb Z_2$ field survives as thin vortices, made of faces with $U_f\approx-1$. They are dilute when the $\mathbb Z_2$ theory is in its topological phase, that of $\mathbb Z_2$ BF theory. We find that this is the case for $\lambda\lesssim0.77$ and every large $A$. The vortices are rarest for small $\lambda$ and, for suitable cutoffs, near the special fugacity $\lambda_0\approx0.54$, at which the $\mathbb Z_2$ theory is exactly topological.

Our statement about the continuum limit is one of universality. Where every face carries many strands and the vortices are dilute, the stack amplitude, boosts included, has the same light field, the same gauge symmetry and the same marginally relevant coupling as SU(2) Yang--Mills theory in four dimensions. We therefore place it in the same universality class. The evidence is of two kinds. Near $\lambda_0$, where the condensate has spin $\frac12$, we rely on a block-spin analysis. There the continuum limit exists, and the coupling runs with the one-loop coefficient of Yang--Mills theory; beyond one loop we use the usual argument of universality (Sec.~\ref{sec:cont}). In the rest of the region the amplitude reduces to the same weakly coupled lattice gauge theory, and we expect the same limit by universality (Sec.~\ref{sec:regimes}).

This is a partial answer to the opening question. For the hypercubic root complex the continuum limit near $\lambda_0$ has no free parameter besides the unit of length. At distances large compared with the lattice spacing, and apart from the bulk free energy, $A$ and $\lambda$ enter only through this unit, and $\gamma$ does not enter at all. By universality the same should hold in the whole region. Whether other root complexes give the same limit is not studied here.

The word scale has a different meaning here than in \cite{Han:2026hyq}. There it is the mean spin, small in the ultraviolet and large in the infrared. Here the bare parameters, and with them the distribution of the spins, stay fixed along the flow, and the scale is the length in units of the lattice spacing. For spin $\frac12$ our flow takes place entirely within the small-spin regime, the ultraviolet regime of \cite{Han:2026hyq}. But small spins are not essential for the gauge theory at the lattice scale; what matters is that every face carries many strands.

The number of strands also separates the gauge-theory regime from the semiclassical regime of gravity, in which every face carries a single strand of large spin. There the spin-foam amplitude, on a fixed triangulation, yields, near a flat geometry, an effective action for the edge lengths. Its leading term is the Regge action of discrete general relativity \cite{Han:2026eff}. Section~\ref{sec:disc} returns to this.

The spin foam is Lorentzian, although this Yang--Mills theory is Euclidean. The gauge group of the spin foam is $SL(2,\mathbb C)$, the strands carry unitary representations of the Lorentz group, and the noncompact boosts are integrated over. We make no Wick rotation. The Euclidean form appears only when many strands act together: once the boosts are locked, a compact SU(2) connection remains, whose weight for weak fields is $e^{-S}$ with the positive Yang--Mills action $S$. This weight does not oscillate, and all four lattice directions enter it alike.

The paper is organized as follows. Section~\ref{sec:amp} defines the stack amplitude. Sections~\ref{sec:cond}--\ref{sec:boosts} study it on the lattice; the result is the dictionary of Table~\ref{tab:dict}. Section~\ref{sec:cont} is a brief account of the continuum limit. It rests on a block-spin analysis of the full amplitude, boosts included, for fugacities near $\lambda_0$. Section~\ref{sec:regimes} extends the picture to other cutoffs and fugacities. Section~\ref{sec:disc} discusses the relation to gravity and the open questions. Two appendices contain the calculations for the thin vortices and for the boosts. The details, including the error estimates, will be published separately.

\section{The stack amplitude}
\label{sec:amp}
We first write the stack amplitude of \cite{Han:2026hyq} as an integral over a Lorentz connection on a periodic hypercubic lattice, with $L^4$ sites and even $L$. The root complex is the lattice itself: its vertices, edges and faces are the sites, links and plaquettes. The amplitude has three ingredients: rotations on the links, boosts at the two ends of every link, and stacks of strands on the faces.

Each site $x$ has eight link ends, the incidences $(x,\pm\mu)$, $\mu=1,\dots,4$. The link $l$ from $x$ to $x+\hat\mu$, with $\hat\mu$ the unit vector in direction $\mu$, carries $U_l=U_{x,\mu}\in SU(2)$, integrated with the Haar probability measure $dU_l$. Every incidence carries a boost $e^{X\cdot\sigma/2}\in SL(2,\mathbb C)$ with rapidity vector $X\in\mathbb R^3$, where $\sigma$ is the triple of Pauli matrices. Boosts are integrated with $d\mu_H(X)=\frac{c_H}{4\pi}(\frac{\sinh|X|}{|X|})^2d^3X$, the invariant measure on the hyperboloid of unit timelike vectors times a constant $c_H>0$. Together, $U_l$ and the boosts at the two ends of $l$ form an $SL(2,\mathbb C)$ transport along the link, $e^{X^{\rm tail}_l\cdot\sigma/2}\,U_l\,e^{-X^{\rm head}_l\cdot\sigma/2}$: the lattice carries a Lorentz connection, written in polar form. The noncompact boosts are where the Lorentzian signature of the spin foam enters. One boost per site is redundant because of local Lorentz invariance, and we fix the rapidity of the incidence $(x,+1)$ to zero. The other seven incidences of each site are free.

A face (plaquette) $f$ based at $x$ in the $\mu\nu$ plane, $\mu<\nu$, has vertices $v_1=x$, $v_2=x+\hat\mu$, $v_3=x+\hat\mu+\hat\nu$, $v_4=x+\hat\nu$, transports $U_1=U_{x,\mu}$, $U_2=U_{x+\hat\mu,\nu}$, $U_3=U_{x+\hat\nu,\mu}^{-1}$, $U_4=U_{x,\nu}^{-1}$, and holonomy $U_f=U_1U_2U_3U_4$ [Fig.~\ref{fig:face}(a)]. At $v_j$ the face arrives through one incidence, with rapidity $X_{\rm in}$, and leaves through another, with rapidity $X_{\rm out}$; the corner element is $G_j=e^{-X_{\rm in}\cdot\sigma/2}e^{X_{\rm out}\cdot\sigma/2}$. A strand of spin $k/2$ ($k=1,2,\dots$) running around $f$ has the amplitude
\begin{equation}
\tau_{f,k}=(k+1)\,\mathrm{Tr}\big[\Phi_k(G_1)R_k(U_1)\,\Phi_k(G_2)R_k(U_2)\,\Phi_k(G_3)R_k(U_3)\,\Phi_k(G_4)R_k(U_4)\big].
\label{eq:tau}
\end{equation}
Here $R_k$ is the spin-$k/2$ representation of SU(2). $D_k$ is the unitary principal-series representation of $SL(2,\mathbb C)$ with discrete label $k$ and continuous label $\rho_k=\gamma(k+2)$; the labels follow the conventions of \cite{Engle:2007wy}, and $\gamma>0$ is the Barbero--Immirzi parameter. $D_k$ contains the SU(2) spins $\frac k2,\frac k2+1,\dots$, each once. $\Phi_k(G)=P_kD_k(G)P_k$ is the compression of $D_k$ to its lowest SU(2) subspace, of spin $k/2$, with orthogonal projector $P_k$.

In words, a strand is a Wilson loop of the Lorentz connection in the representation $D_k$, projected on every link onto the lowest SU(2) subspace, as in the Engle--Pereira--Rovelli--Livine (EPRL) model \cite{Engle:2007wy}. The projection, together with the relation between $\rho_k$ and $k$, implements the simplicity constraint. This is the condition that distinguishes gravity from a topological field theory in the spin-foam construction \cite{Perez:2012wv}: it ties the boost generators of a strand to its rotation generators. The value of $\rho_k$ is that of \cite{Han:2026hyq}. For it the linear simplicity constraint holds weakly on the lowest subspace: its matrix elements there vanish \cite[Eqs.~(189), (190)]{Perez:2012wv}. We shall see in Sec.~\ref{sec:boosts} that this is the reason why a boost acts on a strand like a rotation.

A face carries $n_k\ge0$ strands of spin $k/2$ for each $k$, and its weight is
\begin{equation}
\mathcal F_f=\sum_{(n_k)\neq0,\ \sum_kE_kn_k\le3m+1}\ \prod_{k\ge1}\big[\lambda\,\tau_{f,k}\big]^{n_k},\qquad E_k=k(k+2).
\label{eq:face}
\end{equation}
This is the partition function of a gas of strands. The terms with a given number $\sum_kn_k$ of strands together give the weight of the face in the complex where it is replaced by that many copies, with a factor $\lambda$ per copy. Taken over all faces, the sum over the $n_k$ is thus the sum over the spins and over the complexes of the family. Each strand has the fugacity $\lambda>0$, and every stack contains at least one strand. $E_k$ is four times the SU(2) Casimir $\frac k2(\frac k2+1)$, so we call $\sum_kE_kn_k$ the total Casimir of the stack; the integer $m\ge1$ sets its cap. The cutoff $A$ of \cite{Han:2026hyq} lies here between $3m+1$ and $3m+2$, so that $A\simeq3m$. For these cutoffs the $\mathbb Z_2$ theory is topological at a special fugacity \cite{Han:Z2}.

In loop quantum gravity $\frac12\sqrt{E_k}$ is the area carried by a spin-$\frac k2$ line, in units of $8\pi\gamma$ times the Planck area \cite{Perez:2012wv}; the cap thus bounds the sum of the squared areas of the strands.

The stack amplitude is the integral of the face weights over all rotations and boosts,
\begin{equation}
Z(L;m,\lambda)=\int\prod_ldU_l\prod_{\rm free\ incidences}d\mu_H(X)\ \prod_f\mathcal F_f .
\label{eq:Z}
\end{equation}
The integral converges absolutely, although the boosts range over a noncompact space: the matrix elements of $D_k(G)$ decay exponentially with the rapidity of $G$, and every site has enough corners to damp all its boosts \cite{Kaminski:2010qb,Han:2026hyq}.

\section{Condensation and the Wilson coupling}
\label{sec:cond}
We first set all boosts to the identity. This isolates the weight of the SU(2) holonomies; the boosts are restored in Sec.~\ref{sec:boosts}. Then $\Phi_k$ is the identity, and (\ref{eq:tau}) becomes $\tau_{f,k}=(k+1)\chi_{k/2}(U_f)$ with $\chi_{k/2}$ the character of spin $\frac k2$. The amplitude (\ref{eq:Z}) is an SU(2) lattice gauge theory with the plaquette weight $\mathcal F_m(U_f)$, where
\begin{equation}
\mathcal F_m(U)=\sum_{(n_k)\neq0,\ \sum_kE_kn_k\le3m+1}\ \prod_k\big[\lambda(k+1)\chi_{k/2}(U)\big]^{n_k}.
\label{eq:Fm}
\end{equation}

Its dependence on the holonomy follows from Bose--Einstein condensation \cite{Han:2026hyq}. A stack is a gas of identical bosons, the strands. The spin $\frac k2$ labels the energy level of a strand, the Casimir $E_k$ is the energy of this level, and $n_k$ is its occupation number. The cap $3m+1$ is the total energy available to the gas. In contrast to atoms in a trap, the number of strands is not fixed; only their total energy is limited. The gas can spend its energy on a few strands of large spin or on many strands of small spin. The fugacity decides. At $U=1$ a strand of spin $\frac k2$ multiplies the weight by $\lambda(k+1)^2$, so the gain per unit of energy is $\log[\lambda(k+1)^2]/E_k$. For $\lambda>\lambda_c=\frac38(\frac32)^{1/5}\approx0.407$ this gain is largest in the lowest level, spin $\frac12$ \cite{Han:2026hyq}. For large $m$ the strands then accumulate in this level, as the atoms of a cold Bose gas accumulate in the ground state. A typical stack consists of $m-O(1)$ strands of spin $\frac12$ and of $O(1)$ strands in higher levels. Below $\lambda_c$ the strands condense in a higher level; we return to this case in Sec.~\ref{sec:regimes}. The derivation is given in \cite[Sec.~V]{Han:2026hyq}.

In a condensate all particles are in the same state, and they respond to an external field together. Here the external field is the holonomy $U$ around the face. Each strand of the condensate contributes the same factor $2\lambda\,\mathrm{tr}\,U$, so that
\begin{equation}
\mathcal F_m(U)\simeq(4\lambda)^m\,\big(\tfrac12\mathrm{tr}\,U\big)^m
\label{eq:cond}
\end{equation}
for $U$ near $\pm1$, up to a factor that varies slowly with $U$ and is of order one at $U=1$. A single strand is hardly sensitive to a small field strength, but $m$ strands are. The weight is therefore concentrated in two narrow peaks [Fig.~\ref{fig:face}(b)], at $U=1$ and at $U=-1$. The peak at $U=-1$ is the subject of Sec.~\ref{sec:vort}. Near $U=1$ let $\theta$ be the rotation angle of $U$. Then $\frac12\mathrm{tr}\,U=\cos\frac\theta2$, and the weight is approximately $e^{-m\theta^2/8}$. Wilson's weight $e^{-\beta(1-\frac12\mathrm{tr}U)}$ \cite{Wilson:1974sk} has the same form, $e^{-\beta\theta^2/8}$, with $\beta\simeq m$. The condensate is thus a lattice gauge theory at weak coupling: the more strands condense, the stiffer is the plaquette.

This relation can be made exact, for any stack. Let $U_\theta=e^{\mathrm i\theta\sigma_3/2}$. A strand of spin $\frac k2$ obeys $\chi_{k/2}(U_\theta)/(k+1)=1-\frac{E_k}{24}\theta^2+O(\theta^4)$: its response to the field strength is proportional to its energy. Hence
\begin{equation}
\beta:=-8\frac{d\log\mathcal F_m(U_\theta)}{d(\theta^2)}\Big|_{\theta=0}=\frac13\Big\langle\sum_kE_kn_k\Big\rangle_{m,\lambda},
\label{eq:betaexact}
\end{equation}
where $\langle\cdot\rangle_{m,\lambda}$ is the average over the stacks in (\ref{eq:Fm}) with their positive weights $\prod_k(\lambda(k+1)^2)^{n_k}$ at $U=1$. The Wilson coupling $\beta$ is one third of the mean Casimir, i.e., of the mean energy of the gas. It is an inverse coupling: large $\beta$ is weak coupling.

As in a real Bose gas, the condensate is slightly depleted. First, the cap may leave room for $n$ more spin-$\frac12$ strands. Each of them would multiply the weight at $U=1$ by $z=4\lambda$, so the probability of $n$ is proportional to $z^{-n}$, with mean $1/(z-1)$. Second, a few strands occupy higher levels. Their energy is in general not a multiple of $E_1=3$. Let $\delta\in\{0,\pm1\}$ be its difference from the nearest multiple of 3. The two effects are independent, and the total Casimir of the stack is $3m-3n+\delta$. Hence
\begin{equation}
\beta=m-\frac1{z-1}+\frac{\langle\delta\rangle_\lambda}3+O(e^{-cm}),
\label{eq:beta}
\end{equation}
where $\langle\delta\rangle_\lambda\in[-1,1]$ is the mean of $\delta$ at $U=1$ for $m\to\infty$. Here and below $c>0$ denotes a constant, not always the same. Inside the peak, where $\theta^2\sim1/m$, the plaquette weight agrees with Wilson's up to corrections of relative order $1/m$. The relation $\beta=4/g_0^2=m+O(1)$ defines the bare coupling $g_0$. The cap on the Casimir, which in the spin foam limits the areas, thus fixes the bare coupling of the gauge theory, $g_0^2\simeq4/m\simeq12/A$.

How are the spins on different faces correlated? At trivial boosts the integrand of (\ref{eq:Z}) is a product over faces, so the stacks do not interact directly. In a given gauge field they fluctuate independently. But the gauge field fluctuates as well, and it connects the faces: when the holonomy $U_f$ of a face changes, the spins on this face respond.

To find the response, let $\hat\beta_f=\frac13\sum_kE_kn_k$ be one third of the Casimir of the stack on $f$, so that $\beta$ is its mean at $U_f=1$. Let $\theta_f$ be the rotation angle of $U_f$. For small $\theta_f$ the expansion of the characters gives the mean in a given gauge field,
\begin{equation}
\langle\hat\beta_f\rangle_{U_f}=\beta-\frac{\mathrm{Var}(\hat\beta)}8\,\theta_f^2+O(\theta_f^4),\qquad\mathrm{Var}(\hat\beta)=\frac z{(z-1)^2}+\frac{\mathrm{Var}(\delta)}9+O(e^{-cm}),
\label{eq:spinresp}
\end{equation}
where the variances are taken at $U=1$. A face with a larger field strength carries less Casimir, because the field strength suppresses each strand in proportion to its $E_k$. We now average over the gauge field as well. For two different faces $f$ and $f'$, and apart from the thin vortices of Sec.~\ref{sec:vort}, whose correlations have short range, this gives to leading order
\begin{equation}
\langle\hat\beta_f\hat\beta_{f'}\rangle-\langle\hat\beta_f\rangle\langle\hat\beta_{f'}\rangle\simeq\Big(\frac{\mathrm{Var}(\hat\beta)}8\Big)^2\Big[\langle\theta_f^2\,\theta_{f'}^2\rangle-\langle\theta_f^2\rangle\langle\theta_{f'}^2\rangle\Big].
\label{eq:spincorr}
\end{equation}
The spins are thus correlated through the gauge field, and what they feel is the square of the field strength, i.e., the action density. The fluctuation of a stack has two parts. One part is of order one, but it is confined to a single face. The other part is carried by the gluons. It is small, because $\theta_f^2\sim1/m$, but at weak coupling it falls off only as a power of the distance. At large distances only this part is seen. The area $\frac12\sum_k\sqrt{E_k}\,n_k$ of the stack behaves in the same way, with $\mathrm{Var}(\hat\beta)$ replaced by the covariance of the area with $\hat\beta$. At weak coupling the areas of the spin foam thus couple to pairs of gluons.

\section{Thin vortices and the balanced fugacity}
\label{sec:vort}
The second peak, at $U=-1$, is the place where the stacks differ from Wilson's theory. What does this peak mean? Let all plaquettes be close to $1$ or $-1$. The holonomies around the six faces of an elementary cube multiply to one, once they are transported to a common point. An even number of them is therefore near $-1$. In four dimensions this means that the plaquettes near $-1$ form closed surfaces on the dual lattice. Such a surface is a thin $\mathbb Z_2$ vortex; thin, because it is one lattice spacing wide.

\begin{figure}[t]
\centering
\begin{tikzpicture}[>=stealth,yscale=0.95]
\node at (-1.0,3.2) {\small (a)};
\draw[->] (0,0) -- (6.4,0);
\draw[->] (0,0) -- (0,3.25);
\node[above right] at (0.05,2.95) {\small share of the weight at $U=1$};
\foreach \x/\lab in {0/0.4,2/0.6,4/0.8,6/1} {\draw (\x,0.06) -- (\x,-0.06); \node[below] at (\x,-0.06) {\small $\lab$};}
\node[below] at (6.4,-0.08) {\small $\lambda$};
\foreach \y/\lab in {0.31/0.3,0.93/0.4,1.55/0.5,2.17/0.6,2.79/0.7} {\draw (0.06,\y) -- (-0.06,\y); \node[left] at (-0.05,\y) {\small $\lab$};}
\draw[gray,densely dotted] (1.373,0) -- (1.373,1.550);
\node[gray,above right] at (1.373,0.0) {\small $\lambda_0$};
\draw[thick] plot coordinates {(0.300,1.324) (0.400,1.337) (0.500,1.352) (0.600,1.370) (0.700,1.389) (0.800,1.410) (0.900,1.432) (1.000,1.455) (1.100,1.480) (1.200,1.505) (1.300,1.531) (1.400,1.557) (1.500,1.584) (1.600,1.612) (1.700,1.640) (1.800,1.668) (1.900,1.697) (2.000,1.726) (2.100,1.755) (2.200,1.784) (2.300,1.813) (2.400,1.843) (2.500,1.872) (2.600,1.901) (2.700,1.930) (2.800,1.959) (2.900,1.988) (3.000,2.017) (3.100,2.045) (3.200,2.073) (3.300,2.101) (3.400,2.129) (3.500,2.156) (3.600,2.184) (3.700,2.210) (3.800,2.237) (3.900,2.263) (4.000,2.289) (4.100,2.315) (4.200,2.340) (4.300,2.365) (4.400,2.390) (4.500,2.414) (4.600,2.438) (4.700,2.462) (4.800,2.485) (4.900,2.508) (5.000,2.531) (5.100,2.553) (5.200,2.575) (5.300,2.597) (5.400,2.618) (5.500,2.639) (5.600,2.660) (5.700,2.681) (5.800,2.701)};
\draw[thick,dashed] plot coordinates {(0.300,1.776) (0.400,1.763) (0.500,1.748) (0.600,1.730) (0.700,1.711) (0.800,1.690) (0.900,1.668) (1.000,1.645) (1.100,1.620) (1.200,1.595) (1.300,1.569) (1.400,1.543) (1.500,1.516) (1.600,1.488) (1.700,1.460) (1.800,1.432) (1.900,1.403) (2.000,1.374) (2.100,1.345) (2.200,1.316) (2.300,1.287) (2.400,1.257) (2.500,1.228) (2.600,1.199) (2.700,1.170) (2.800,1.141) (2.900,1.112) (3.000,1.083) (3.100,1.055) (3.200,1.027) (3.300,0.999) (3.400,0.971) (3.500,0.944) (3.600,0.916) (3.700,0.890) (3.800,0.863) (3.900,0.837) (4.000,0.811) (4.100,0.785) (4.200,0.760) (4.300,0.735) (4.400,0.710) (4.500,0.686) (4.600,0.662) (4.700,0.638) (4.800,0.615) (4.900,0.592) (5.000,0.569) (5.100,0.547) (5.200,0.525) (5.300,0.503) (5.400,0.482) (5.500,0.461) (5.600,0.440) (5.700,0.419) (5.800,0.399)};
\node at (3.3,2.62) {\small even Casimir};
\node at (3.0,0.45) {\small odd Casimir};
\begin{scope}[shift={(8.7,0)}]
\node at (-1.0,3.2) {\small (b)};
\draw[->] (0,0) -- (6.4,0);
\draw[->] (0,0) -- (0,3.25);
\node[above right] at (0.05,2.95) {\small $\mathcal F_m(-U)/\mathcal F_m(1)$};
\foreach \x/\lab in {0.1/-1,1.55/-0.5,3/0,4.45/0.5,5.9/1} {\draw (\x,0.06) -- (\x,-0.06); \node[below] at (\x,-0.06) {\small $\lab$};}
\node[below] at (6.4,-0.08) {\small $\theta$};
\foreach \y/\lab in {0.09/-0.1,1.05/0,2.01/0.1,2.97/0.2} {\draw (0.06,\y) -- (-0.06,\y); \node[left] at (-0.05,\y) {\small $\lab$};}
\draw[thick,dashed] plot coordinates {(0.100,1.050) (0.148,1.050) (0.197,1.050) (0.245,1.050) (0.293,1.050) (0.342,1.050) (0.390,1.050) (0.438,1.050) (0.487,1.050) (0.535,1.050) (0.583,1.050) (0.632,1.050) (0.680,1.050) (0.728,1.050) (0.777,1.050) (0.825,1.050) (0.873,1.049) (0.922,1.049) (0.970,1.049) (1.018,1.049) (1.067,1.048) (1.115,1.047) (1.163,1.046) (1.212,1.045) (1.260,1.044) (1.308,1.042) (1.357,1.040) (1.405,1.037) (1.453,1.034) (1.502,1.030) (1.550,1.025) (1.598,1.019) (1.647,1.012) (1.695,1.003) (1.743,0.994) (1.792,0.982) (1.840,0.969) (1.888,0.955) (1.937,0.938) (1.985,0.920) (2.033,0.900) (2.082,0.878) (2.130,0.854) (2.178,0.828) (2.227,0.800) (2.275,0.772) (2.323,0.742) (2.372,0.711) (2.420,0.680) (2.468,0.649) (2.517,0.619) (2.565,0.589) (2.613,0.561) (2.662,0.534) (2.710,0.510) (2.758,0.489) (2.807,0.471) (2.855,0.457) (2.903,0.447) (2.952,0.440) (3.000,0.438) (3.048,0.440) (3.097,0.447) (3.145,0.457) (3.193,0.471) (3.242,0.489) (3.290,0.510) (3.338,0.534) (3.387,0.561) (3.435,0.589) (3.483,0.619) (3.532,0.649) (3.580,0.680) (3.628,0.711) (3.677,0.742) (3.725,0.772) (3.773,0.800) (3.822,0.828) (3.870,0.854) (3.918,0.878) (3.967,0.900) (4.015,0.920) (4.063,0.938) (4.112,0.955) (4.160,0.969) (4.208,0.982) (4.257,0.994) (4.305,1.003) (4.353,1.012) (4.402,1.019) (4.450,1.025) (4.498,1.030) (4.547,1.034) (4.595,1.037) (4.643,1.040) (4.692,1.042) (4.740,1.044) (4.788,1.045) (4.837,1.046) (4.885,1.047) (4.933,1.048) (4.982,1.049) (5.030,1.049) (5.078,1.049) (5.127,1.049) (5.175,1.050) (5.223,1.050) (5.272,1.050) (5.320,1.050) (5.368,1.050) (5.417,1.050) (5.465,1.050) (5.513,1.050) (5.562,1.050) (5.610,1.050) (5.658,1.050) (5.707,1.050) (5.755,1.050) (5.803,1.050) (5.852,1.050) (5.900,1.050)};
\draw[very thick] plot coordinates {(0.100,1.050) (0.148,1.050) (0.197,1.050) (0.245,1.050) (0.293,1.050) (0.342,1.050) (0.390,1.050) (0.438,1.050) (0.487,1.050) (0.535,1.050) (0.583,1.050) (0.632,1.050) (0.680,1.050) (0.728,1.050) (0.777,1.050) (0.825,1.050) (0.873,1.050) (0.922,1.050) (0.970,1.050) (1.018,1.050) (1.067,1.050) (1.115,1.050) (1.163,1.050) (1.212,1.050) (1.260,1.050) (1.308,1.050) (1.357,1.050) (1.405,1.050) (1.453,1.050) (1.502,1.050) (1.550,1.050) (1.598,1.050) (1.647,1.050) (1.695,1.050) (1.743,1.050) (1.792,1.050) (1.840,1.050) (1.888,1.050) (1.937,1.050) (1.985,1.050) (2.033,1.050) (2.082,1.050) (2.130,1.050) (2.178,1.050) (2.227,1.050) (2.275,1.050) (2.323,1.050) (2.372,1.050) (2.420,1.050) (2.468,1.050) (2.517,1.050) (2.565,1.050) (2.613,1.050) (2.662,1.050) (2.710,1.050) (2.758,1.050) (2.807,1.050) (2.855,1.050) (2.903,1.050) (2.952,1.050) (3.000,1.050) (3.048,1.050) (3.097,1.050) (3.145,1.050) (3.193,1.050) (3.242,1.050) (3.290,1.050) (3.338,1.050) (3.387,1.050) (3.435,1.050) (3.483,1.050) (3.532,1.050) (3.580,1.050) (3.628,1.050) (3.677,1.050) (3.725,1.050) (3.773,1.050) (3.822,1.050) (3.870,1.050) (3.918,1.050) (3.967,1.050) (4.015,1.050) (4.063,1.050) (4.112,1.050) (4.160,1.050) (4.208,1.050) (4.257,1.050) (4.305,1.050) (4.353,1.050) (4.402,1.050) (4.450,1.050) (4.498,1.050) (4.547,1.050) (4.595,1.050) (4.643,1.050) (4.692,1.050) (4.740,1.050) (4.788,1.050) (4.837,1.050) (4.885,1.050) (4.933,1.050) (4.982,1.050) (5.030,1.050) (5.078,1.050) (5.127,1.050) (5.175,1.050) (5.223,1.050) (5.272,1.050) (5.320,1.050) (5.368,1.050) (5.417,1.050) (5.465,1.050) (5.513,1.050) (5.562,1.050) (5.610,1.050) (5.658,1.050) (5.707,1.050) (5.755,1.050) (5.803,1.050) (5.852,1.050) (5.900,1.050)};
\draw[thick] plot coordinates {(0.100,1.050) (0.148,1.050) (0.197,1.050) (0.245,1.050) (0.293,1.050) (0.342,1.050) (0.390,1.050) (0.438,1.050) (0.487,1.050) (0.535,1.050) (0.583,1.050) (0.632,1.050) (0.680,1.050) (0.728,1.051) (0.777,1.051) (0.825,1.051) (0.873,1.051) (0.922,1.052) (0.970,1.053) (1.018,1.054) (1.067,1.055) (1.115,1.057) (1.163,1.059) (1.212,1.061) (1.260,1.065) (1.308,1.069) (1.357,1.074) (1.405,1.081) (1.453,1.089) (1.502,1.099) (1.550,1.111) (1.598,1.125) (1.647,1.142) (1.695,1.162) (1.743,1.185) (1.792,1.211) (1.840,1.242) (1.888,1.276) (1.937,1.315) (1.985,1.359) (2.033,1.406) (2.082,1.459) (2.130,1.515) (2.178,1.576) (2.227,1.641) (2.275,1.709) (2.323,1.779) (2.372,1.851) (2.420,1.924) (2.468,1.997) (2.517,2.069) (2.565,2.139) (2.613,2.206) (2.662,2.268) (2.710,2.324) (2.758,2.374) (2.807,2.416) (2.855,2.450) (2.903,2.475) (2.952,2.490) (3.000,2.495) (3.048,2.490) (3.097,2.475) (3.145,2.450) (3.193,2.416) (3.242,2.374) (3.290,2.324) (3.338,2.268) (3.387,2.206) (3.435,2.139) (3.483,2.069) (3.532,1.997) (3.580,1.924) (3.628,1.851) (3.677,1.779) (3.725,1.709) (3.773,1.641) (3.822,1.576) (3.870,1.515) (3.918,1.459) (3.967,1.406) (4.015,1.359) (4.063,1.315) (4.112,1.276) (4.160,1.242) (4.208,1.211) (4.257,1.185) (4.305,1.162) (4.353,1.142) (4.402,1.125) (4.450,1.111) (4.498,1.099) (4.547,1.089) (4.595,1.081) (4.643,1.074) (4.692,1.069) (4.740,1.065) (4.788,1.061) (4.837,1.059) (4.885,1.057) (4.933,1.055) (4.982,1.054) (5.030,1.053) (5.078,1.052) (5.127,1.051) (5.175,1.051) (5.223,1.051) (5.272,1.051) (5.320,1.050) (5.368,1.050) (5.417,1.050) (5.465,1.050) (5.513,1.050) (5.562,1.050) (5.610,1.050) (5.658,1.050) (5.707,1.050) (5.755,1.050) (5.803,1.050) (5.852,1.050) (5.900,1.050)};
\node[right] at (3.55,2.2) {\small $\lambda=0.7$};
\node[right] at (4.6,1.3) {\small $\lambda=\lambda_0$};
\node[right] at (3.75,0.5) {\small $\lambda=0.45$};
\end{scope}
\end{tikzpicture}
\caption{The balanced fugacity, computed exactly at trivial boosts for the cap $3m+1$ with $m=100$. $\lambda$ is the fugacity per strand. (a) Shares of the stacks with even (solid) and with odd (dashed) total Casimir $E$ in the plaquette weight $\mathcal F_m(1)$. At holonomy $-1$ the two classes have opposite signs, so $\mathcal F_m(-1)/\mathcal F_m(1)$ is the solid minus the dashed curve. They cross at $\lambda_0\approx0.54$. (b) Weight of a plaquette with holonomy $-U$, relative to its value at $1$, as a function of the rotation angle $\theta$ of $U$; the holonomy is $-1$ at $\theta=0$. The peak is negative below $\lambda_0$, positive above, and disappears at $\lambda_0$. This is the sign of the weight, not of the Yang--Mills coupling: the coupling is given by the width of the peak, and $\beta\simeq m>0$ on both sides of $\lambda_0$. For odd $m$ the two curves in (a) are exchanged, and the signs in (b) are reversed.}
\label{fig:peak}
\end{figure}
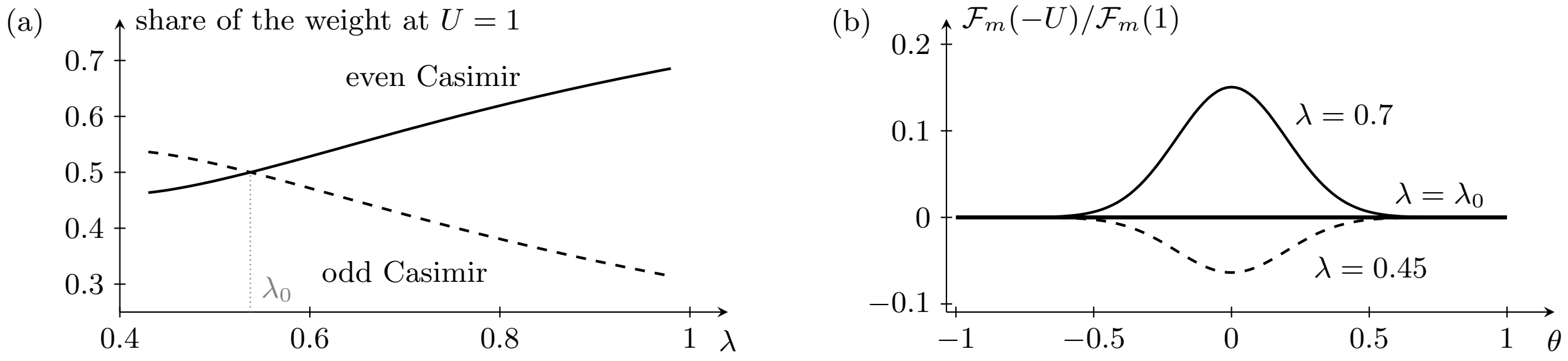

How large is the second peak? Under $U\to-U$ a strand of spin $\frac k2$ is multiplied by $(-1)^k$. Its Casimir $E_k=k(k+2)$ is even for even $k$ and odd for odd $k$. A whole stack is therefore multiplied by $(-1)^E$, where $E$ is its total Casimir. Let $\mathcal N_E$ be the total weight at $U=1$ of all stacks with Casimir $E$. Then
\begin{equation}
\mathcal F_m(1)=\sum_{E\le3m+1}\mathcal N_E,\qquad\mathcal F_m(-1)=\sum_{E\le3m+1}(-1)^E\,\mathcal N_E .
\label{eq:parity}
\end{equation}
At $U=1$ all stacks add up. At $U=-1$ the stacks with even and with odd Casimir have opposite signs, and the two classes compete. For $\lambda>\lambda_c$ and large $m$ the result is
\begin{equation}
\frac{\mathcal F_m(-1)}{\mathcal F_m(1)}=(-1)^m\eta(\lambda)+O(e^{-cm}),
\label{eq:flip}
\end{equation}
with a function $\eta$ of the fugacity alone, which is computed in Appendix~\ref{app:peak}. The sign $(-1)^m$ is that of a condensate of $m$ strands of spin $\frac12$, with Casimir $3m$.

Which class wins depends on the fugacity [Fig.~\ref{fig:peak}(a)]. For large $\lambda$ almost every stack consists of $m$ strands of spin $\frac12$. The class with the parity of $3m$ then wins, and $\eta\to1$. For smaller $\lambda$ more strands are missing. Each missing strand changes the class, and this lowers $\eta$. But $\eta$ becomes negative only because spin-1 strands appear as well. A spin-1 strand has Casimir 8 and takes the place of three spin-$\frac12$ strands with Casimir 9, so it moves a stack from one class to the other. Just above $\lambda_c$ the other class wins, and $\eta<0$. In between there is one fugacity at which the two classes have equal weight, the balanced fugacity $\lambda_0\approx0.54$. There the contributions to $\mathcal F_m(-1)$ cancel, and the peak at $U=-1$ disappears [Fig.~\ref{fig:peak}(b)].

What does this mean for the vortices? For $m\to\infty$ on a fixed lattice, $(-1)^m\eta$ is the weight of a face with flux, i.e., with the $\mathbb Z_2$ holonomy $-1$, relative to a face without flux, in the $\mathbb Z_2$ gauge theory of \cite{Han:Z2}. At $\lambda_0$ a face with flux has weight zero. Only flat $\mathbb Z_2$ connections then contribute, and the theory is $\mathbb Z_2$ BF theory, which is topological \cite{Han:Z2}. To reach this point exactly, the fugacity must be tuned. We work near it because the thin vortices are rare there; in Sec.~\ref{sec:regimes} we argue that the tuning is not essential. Away from $\lambda_0$ the weight $(-1)^m\eta$ of a flux does not decrease with $m$. For Wilson's weight, in contrast, a thin vortex costs $e^{-2\beta}$ per face and disappears at weak coupling.

At $\lambda_0$ the weight vanishes at $U=-1$ itself, up to exponentially small terms, but not next to it. The relevant holonomies lie within an angle of order $m^{-1/2}$ from $-1$. Integrated over them, the weight of a plaquette near $-1$ relative to that of a plaquette near $1$ is of order $1/m$ (Appendix~\ref{app:peak}). At the balanced fugacity thin vortices are thus suppressed, although only as a power of $1/m$ rather than exponentially. Near $\lambda_0$, $|\eta|$ is small and the vortices are dilute. The plaquette weight is negative near $U=-1$ whenever $(-1)^m\eta<0$. This sign has no effect on the Yang--Mills coupling, which is $\beta\simeq m$ at both peaks. It also cancels in the product over all faces, because for even $L$ the number of plaquettes near $-1$ is even. The block-spin steps below do not need a positive weight.

\section{Frozen boosts}
\label{sec:boosts}
We now restore the boosts and show that, at quadratic order, they decouple from the gauge field and do not propagate. The boosts enter only through the compressed matrices $\Phi_k(G_j)$. Let $J_a$ and $K_a$ be the rotation and boost generators of $D_k$, so that $D_k(e^{\mathrm i\alpha\cdot\sigma/2})=e^{\mathrm i\alpha\cdot J}$ and $D_k(e^{X\cdot\sigma/2})=e^{\mathrm iX\cdot K}$. A boost generator maps the lowest subspace into itself and into the next one, of spin $\frac k2+1$ \cite[Eqs.~(185), (186)]{Perez:2012wv}. The first part is a rotation: $P_kK_aP_k=\gamma J_aP_k$. The coefficient is the same for all spins. It follows from the second Casimir operator $J\cdot K=\frac14k\rho_k$, because $J^2=\frac14k(k+2)$ on the lowest subspace and $\rho_k=\gamma(k+2)$. We choose the sign of $J\cdot K$ as in \cite{Perez:2012wv}. It is a convention, and the literature differs: in \cite{Engle:2007wy} it is negative, and \cite{Han:2026hyq} writes boosts as $e^{-\mathrm iX\cdot K}$. The opposite sign amounts to $X\to-X$ for all boosts and does not change the amplitude, because the measure is even in $X$. The relation $P_kK_aP_k=\gamma J_aP_k$ is the simplicity constraint in its weak form: on a strand, a boost generator is $\gamma$ times a rotation generator. The second part costs norm. The Casimir $J^2-K^2=\frac14(k^2-\rho_k^2-4)$ \cite[Eq.~(182)]{Perez:2012wv} gives $P_kK^2P_k=(\frac{k+2}2+\frac{\rho_k^2}4)P_k$, and rotation invariance distributes it equally over the three directions:
\begin{equation}
P_kK_aP_k=\gamma J_aP_k,\qquad\frac{\mathrm{Tr}(P_kK_aK_bP_k)}{k+1}=\frac{\delta_{ab}}3\Big(\frac{k+2}2+\frac{\rho_k^2}4\Big).
\label{eq:WE}
\end{equation}
For a spin-$\frac12$ strand this gives, to second order in $X$,
\begin{equation}
\Phi_1(e^{X\cdot\sigma/2})=\exp\Big(\mathrm i\gamma X\cdot\frac\sigma2-\frac{1+\gamma^2}4|X|^2\Big)+O(|X|^3).
\label{eq:C1}
\end{equation}
A boost of rapidity $X$ thus acts on the strand as a rotation by the angle $\gamma|X|$ about $X$, damped by a Gaussian. The damping is the norm lost when the boosted state is projected back onto the lowest subspace.

For a whole face, write $U_f=e^{\mathrm i\theta_f\cdot\sigma/2}$, where $\theta_f\in\mathbb R^3$ is now the rotation vector, and let $\tilde\xi_j$ be the relative rapidity $X_{\rm out}-X_{\rm in}$ at the corner $v_j$, transported to $v_1$. Expanding (\ref{eq:tau}) to second order in all fields with the help of (\ref{eq:WE}), and completing the square, we find for every $k$
\begin{equation}
\frac{\tau_{f,k}}{(k+1)^2}=1-\frac{E_k}{24}\Big|\theta_f+\gamma\sum_{j}\tilde\xi_j\Big|^2-\frac{(k+2)(1+\gamma^2)}{12}\sum_j|\tilde\xi_j|^2+\dots,
\label{eq:faceexp}
\end{equation}
where the dots are of third order. The formula has a simple origin. By (\ref{eq:WE}) every corner contributes a small rotation and a Gaussian damping. The four corner rotations add up with the rotation of the links to a total rotation vector $\theta_f+\gamma\sum_j\tilde\xi_j$, and the normalized character of a small rotation $\varphi$ is $1-\frac{E_k}{24}|\varphi|^2$. The four damping factors multiply, which gives the last term.

The corner boosts thus induce a rotation $\gamma\sum_j\tilde\xi_j$ that adds to the field strength $\theta_f$. This rotation is a change of variables of the gauge field. Let $U_l=e^{\mathrm i\alpha_l\cdot\sigma/2}$ with small $\alpha_l$, so that $\theta_f=(\mathrm{curl}\,\alpha)_f$ to leading order, where the lattice curl sums the link variables around $f$ with the signs of the transports. The out-incidence at $v_j$ and the in-incidence at $v_{j+1}$ are the two ends of one link, so $\sum_j\tilde\xi_j=(\mathrm{curl}\,\Delta X)_f$ to leading order, with $\Delta X_l=X_l^{\rm tail}-X_l^{\rm head}$ the boost part of the Lorentz transport along $l$. The strands therefore see only the combination
\begin{equation}
\tilde U_l=e^{\mathrm i\gamma\Delta X_l\cdot\sigma/2}\,U_l,\qquad\alpha'_l=\alpha_l+\gamma\,\Delta X_l,
\label{eq:AB}
\end{equation}
the rotation part of the Lorentz connection plus $\gamma$ times its boost part. This is the combination that defines the Ashtekar--Barbero connection in the canonical theory \cite{Perez:2012wv}. At fixed boosts $\tilde U_l$ is again Haar distributed, so the shift costs nothing, and it works for all stacks at once because the coefficient $\gamma$ does not depend on $k$. Averaging (\ref{eq:faceexp}) over the stacks with the weights of (\ref{eq:betaexact}), and including the measure of the boosts, we find that the quadratic part of $-\log$ of the integrand of (\ref{eq:Z}) is
\begin{align}
&\sum_f\frac{\beta}8\big|(\mathrm{curl}\,\alpha')_f\big|^2+\sum_x\mathcal Q_x,\label{eq:split}\\
&\mathcal Q_x=\frac{1+\gamma^2}{12}\Big\langle\sum_k(k+2)n_k\Big\rangle_{m,\lambda}\sum_{\text{corners at }x}\big|X_{\rm out}-X_{\rm in}\big|^2-\frac13\sum_{\text{free incidences at }x}|X|^2 .
\label{eq:Qx}
\end{align}
The first term is the small-field Wilson action with the coupling (\ref{eq:betaexact}), now for the connection $\alpha'$. In $\mathcal Q_x$ the first part is the damping in (\ref{eq:faceexp}), added up over the strands of a stack, and the second part comes from the measure $d\mu_H(X)$ of the boosts, which contains the factor $(\sinh|X|/|X|)^2\simeq e^{|X|^2/3}$. The derivation is given in Appendix~\ref{app:boosts}. $\mathcal Q_x$ couples only the rapidities at a single site: there is no boost propagator. Since $\langle\sum_k(k+2)n_k\rangle_{m,\lambda}=3m+O(1)$ in the condensate, the stiffness of $\mathcal Q_x$ is $\frac14(1+\gamma^2)m$ per corner. The 24 corners at $x$ (six planes, four corners in each) join every incidence to all others except the opposite one, and one rapidity is fixed to zero, so $\mathcal Q_x$ is positive definite for large $m$. One may picture the eight incidences of a site as points in rapidity space, connected by 24 springs. The springs become stiffer as the condensate grows, and none of them connects different sites.

At quadratic order the boosts are therefore massive modes confined to single sites, with rapidities of order $(m(1+\gamma^2))^{-1/2}$. The Lorentz frames at the eight link ends of a site are locked to each other, and the only soft field is the SU(2) connection $\alpha'$. Its coupling $\beta$ does not depend on $\gamma$ at this order. The terms of higher order are included in the block-spin analysis of Sec.~\ref{sec:cont}.

\begin{table}[t]
\caption{Dictionary between the condensed spin-foam stack and SU(2) gauge theory. $3m+1$: cap on the total Casimir $\sum_kE_kn_k$ of a stack with $n_k$ strands of spin $k/2$, $E_k=k(k+2)$; $\lambda$: strand fugacity; $\langle\cdot\rangle$: mean over stacks at trivial holonomy and boosts; $g_0$: bare coupling; $(-1)^m\eta(\lambda)$: ratio of the plaquette weights at holonomy $-1$ and $1$; $\lambda_0$: the zero of $\eta$; $\gamma$: Barbero--Immirzi parameter; $U_l$, $\Delta X_l$: rotation and boost parts of the Lorentz transport along the link $l$; $\sigma$: Pauli matrices. The last three rows hold at quadratic order in the fields.}
\label{tab:dict}
\begin{ruledtabular}
\begin{tabular}{p{0.38\textwidth}p{0.56\textwidth}}
spin-foam stack & SU(2) gauge theory \\ \hline
\raggedright one third of the mean Casimir, $\frac13\langle\sum_kE_kn_k\rangle=m+O(1)$ & Wilson coupling $\beta=4/g_0^2$, (\ref{eq:betaexact}), (\ref{eq:beta}) \\
$m\to\infty$ at a fixed number of lattice sites & zero coupling; locally a $\mathbb Z_2$ gauge theory \cite{Han:Z2} \\
$m\to\infty$ at fixed physical size, $\lambda$ near $\lambda_0$ & continuum limit, lattice spacing $e^{-3\pi^2m/11+O(\log m)}$ in physical units, (\ref{eq:scale}) \\
flipped peak $(-1)^m\eta(\lambda)$ & weight of a thin $\mathbb Z_2$ vortex per face; of order $1/m$ at $\lambda_0$, (\ref{eq:vortex}) \\
\raggedright part of the Casimir fluctuations correlated between faces & fluctuation of the action density, (\ref{eq:spincorr}) \\
\raggedright $e^{\mathrm i\gamma\Delta X_l\cdot\sigma/2}U_l$: rotation plus $\gamma$ times boost & gauge field (Ashtekar--Barbero combination), (\ref{eq:AB}) \\
\raggedright relative rapidities of the boosts at a site & massive modes without propagator, rapidities $\sim(m(1+\gamma^2))^{-1/2}$
\end{tabular}
\end{ruledtabular}
\end{table}

\section{Continuum limit}
\label{sec:cont}
The stacks are at weak bare coupling, $g_0^2\simeq4/m$. Physical lengths are then exponentially large in lattice units. To reach them, we integrate out the short-distance fluctuations with block-spin steps, in the spirit of the constructive renormalization group of Ba{\l}aban \cite{Balaban:1985yy} and of Magnen, Rivasseau and S\'en\'eor \cite{Magnen:1992wv}. The analysis holds for large $m$ and for fugacities in an interval around $\lambda_0$. Here we summarize its results; the details will be published separately.

\subsection{Block-spin steps and the running coupling}
The lattice is divided into blocks of $3^4$ sites, and every block becomes one site of a coarser lattice. In one step we first introduce the link variables of the coarser lattice: each of them is an average of the parallel transports between two neighbouring blocks, up to a small random spread. We then integrate over the original link variables while the coarse ones are held fixed. The result is a new weight, which depends only on the coarse link variables. An SU(2) link variable is an SO(3) rotation together with a sign. The first step also integrates out the boosts and sums over these signs, which includes the sum over the thin vortices. The coarse links are then SO(3) rotations, which for weak fields describe the same connection. The integral of the new weight over the coarse link variables is again the original amplitude $Z$. After several steps the same amplitude is thus written as an effective gauge theory on a coarser lattice, of spacing $r$ in units of the original one.

This rewriting is exact, but the new action has no closed form and contains all powers of the fields. We evaluate it by an expansion around small fields. Its quadratic part is, for slowly varying fields, again $\frac w2\sum_f|(\mathrm{curl}\,\alpha)_f|^2$. This defines the inverse squared coupling $w=1/g^2$ at the scale $r$, and the expansion is in powers of $1/w$. The bare stacks have $w=\beta/4\simeq m/4$ by (\ref{eq:split}). The quadratic part alone would not make $w$ run. Gauge invariance completes it to the Yang--Mills action. This contains the cubic and quartic self-interactions of the gluons, which change $w$ at one loop in every step. That gauge invariance survives the integration over the boosts is shown in Sec.~\ref{sec:gauge}. The effects beyond one loop are not computed but bounded. The terms of higher order in the fields and the strong fields are the subject of Sec.~\ref{sec:one}. As long as $w(r)$ is large, the result is
\begin{equation}
w(r)=\frac m4-h\log r+O(\log m),\qquad h=\frac{11}{12\pi^2}.
\label{eq:flow}
\end{equation}
This is asymptotic freedom: the coupling is weak at the lattice scale and grows with the length. The correction contains the effects of higher loops, which can grow like $\log m$, and bounded shifts from the difference $\beta-m$ in (\ref{eq:beta}), from the vortices and the boosts, from the terms of higher order in the action (Sec.~\ref{sec:one}), and from the fluctuations of the gauge field inside the first blocks.

The coefficient $h$ is that of SU(2) Yang--Mills theory. Its one-loop beta function is $r\,dg/dr=b_0g^3$ with $b_0=\frac{11}{24\pi^2}$ \cite{Gross:1973id,Politzer:1973fx}, which for $w=1/g^2$ means $r\,dw/dr=-2b_0=-h$.

The boosts do not enter $h$. They only shift the starting value of $w$. Two boosts in different directions do not commute and leave a small rotation at a corner, which is quadratic in the rapidities and cannot be absorbed into the links. The boosts adapt to the field strength through this rotation and thereby reduce its cost, so integrating over them lowers $w$. For large $m$ the shift is $-\frac1{72}$, whatever the value of $\gamma$. The calculation is given in Appendix~\ref{app:boosts}.

\subsection{Gauge invariance after integrating out the boosts}
\label{sec:gauge}
The first block-spin step integrates out the boosts. Is the remaining theory of the links still gauge invariant? The question matters, because only gauge invariance forbids a mass term for the gluons. We now show that the invariance is exact, for all field strengths.

A gauge transformation is a rotation $\omega_x\in SU(2)$ at every site. It acts on the links and on the boosts of all incidences at $x$,
\begin{equation}
U_{x,\mu}\to \omega_xU_{x,\mu}\omega_{x+\hat\mu}^{-1},\qquad e^{X\cdot\sigma/2}\to \omega_x\,e^{X\cdot\sigma/2}\,\omega_x^{-1}.
\label{eq:gauge}
\end{equation}
The second rule turns all rapidity vectors at $x$ by the same rotation. Every corner element $G$ at $x$ then becomes $\omega_xG\omega_x^{-1}$. The projector $P_k$ commutes with rotations, because it projects onto a complete SU(2) multiplet. Hence
\begin{equation}
\Phi_k(\omega_xG\omega_x^{-1})=R_k(\omega_x)\,\Phi_k(G)\,R_k(\omega_x)^{-1}.
\label{eq:gaugePhi}
\end{equation}
In the trace (\ref{eq:tau}) every corner stands between the two transports that meet there, and its factors $R_k(\omega_x)^{\pm1}$ cancel those of the transports. The integrand of (\ref{eq:Z}) is therefore unchanged if links and rapidities are transformed together.

Now we integrate over the boosts at fixed links. Let $\Omega[U]=\int\prod d\mu_H(X)\prod_f\mathcal F_f(U,X)$ be the weight that remains, and let $U^\omega$ and $X^\omega$ be the transformed variables. Then
\begin{equation}
\Omega[U^\omega]=\int\prod d\mu_H(X)\prod_f\mathcal F_f(U^\omega,X)=\int\prod d\mu_H(X)\prod_f\mathcal F_f(U^\omega,X^\omega)=\Omega[U].
\label{eq:gaugeW}
\end{equation}
In the second step we rename the integration variables, $X\to X^\omega$. This is allowed because $d\mu_H(X)$ depends only on $|X|$, and because a rapidity that is fixed to zero stays zero under rotations. The last step is the invariance of the integrand.

The same holds for the connection $\alpha'$ of Sec.~\ref{sec:boosts}. To leading order $\tilde U_l=e^{\mathrm i\gamma X_l^{\rm tail}\cdot\sigma/2}\,U_l\,e^{-\mathrm i\gamma X_l^{\rm head}\cdot\sigma/2}$. Each rapidity rotates with its own link end, so $\tilde U_l$ transforms like $U_l$. A mass term $\sum_l|\alpha_l|^2$ is not invariant, because a gauge transformation shifts $\alpha_l$ by a lattice gradient. The boosts therefore cannot generate it. The block-spin steps preserve the invariance as well: the parallel transports from which the coarse links are built transform like links, and the random spread around their average has no preferred direction.

\subsection{Why one coupling is enough}
\label{sec:one}
In Sec.~\ref{sec:boosts} we kept only the terms quadratic in the fields. The stacks also have interactions of higher order, of the links among themselves and with the boosts and the spins. The block-spin steps keep all these interactions, but three properties make them harmless at long distances.

The first is locality. The boosts stay locked beyond quadratic order: at a fixed weak block-spin field, i.e., one with small plaquette angles, the correlations of small boosts and of the areas decay exponentially in lattice units. Correlations over longer distances arise only from the fluctuations of the gauge field, as in (\ref{eq:spincorr}). Integrating out the boosts and the spins together with the fine links leaves, for such fields, a gauge-invariant action for the block-spin field, local up to exponentially small tails.

The second is symmetry. We use the same $\lambda$ and $A$ on all faces. Translations, permutations of the axes and reflections of the lattice then only relabel the two-complex, and the amplitude does not change. The boost fixed at each site may be any of the eight, by local Lorentz invariance, and the real traces $\tau_{f,k}$ \cite{Han:2026hyq} do not depend on the orientation of a face. Gauge invariance forbids a mass term. The lattice symmetries then allow only one term of dimension four, $\sum_{\mu<\nu}\mathrm{tr}\,F_{\mu\nu}^2$ with $F_{\mu\nu}$ the field strength of the SU(2) connection. Its coefficient is proportional to $w$.

The third is power counting. It shows that the coefficients of all other terms forget their bare values. Let us write the action for weak fields as
\begin{equation}
S=w\Big[\frac12\sum_f|\theta_f|^2+\sum_i\kappa_iO_i\Big],
\label{eq:Skappa}
\end{equation}
where $\theta_f$ is the rotation vector of the holonomy around $f$, i.e., the field strength on the face. The $O_i$ are sums over the lattice of the other local gauge-invariant terms, with coefficients $\kappa_i$ in units of $w$. The dimension $d_i$ of $O_i$ counts two for each field strength and one for each derivative, and the symmetries leave only $d_i\ge6$. Examples are $\sum|\nabla\theta|^2$ with $d=6$, where $\nabla$ is the covariant difference between neighbouring faces, and $\sum_f|\theta_f|^4$ with $d=8$. The bare condensate is a simple case. By (\ref{eq:cond}) its action per face is, with $w=\frac m4$,
\begin{equation}
-m\log\cos\frac{|\theta_f|}2=w\Big[\frac12|\theta_f|^2+\frac1{48}|\theta_f|^4+\dots\Big].
\label{eq:quartic}
\end{equation}
The bare $\kappa_i$ do not contain $m$. The spins and the boosts change them only by amounts of order $1/m$. For the spins this is the slowly varying factor left out in (\ref{eq:cond}). For the boosts the reason is that a term linear in a rapidity never survives. By (\ref{eq:WE}) such a term acts on every strand as a rotation by $\gamma X$ of a link end, and it is absorbed for any field strength into the shifted links $\tilde U_l$, from which the coarse links are built. The boosts thus have no effect at tree level. Their fluctuations, like the thin vortices, add to $S$ only terms without the factor $w$.

What does a block-spin step do to the $O_i$? Take a field that varies slowly. A coarse link consists of three fine links in a row, and a coarse plaquette contains nine fine ones. The field strength on a coarse face is therefore $\theta'\simeq9\,\theta$. A derivative gives another factor 3, because neighbouring faces are three times farther apart. The number of sites decreases by $3^4=81$. In terms of the coarse field, the Yang--Mills term and the two examples become
\begin{equation}
\sum|\theta|^2=\frac{81}{9^2}\sum|\theta'|^2,\qquad\sum|\nabla\theta|^2=\frac{81}{9^2\cdot3^2}\sum|\nabla\theta'|^2,\qquad\sum|\theta|^4=\frac{81}{9^4}\sum|\theta'|^4 .
\label{eq:rescale}
\end{equation}
The factors are $1$, $3^{-2}$ and $3^{-4}$. A term of dimension $d$ is multiplied by $3^{4-d}$. The Yang--Mills term keeps its coefficient; it is marginal, and only loops can change $w$. All other terms shrink; they are irrelevant.

The step also creates new terms, because the fine links are integrated out. For large $w$ the integral is dominated by the minimum of the exponent at fixed coarse links. The action and the exponent of the random spread are both proportional to $w$. The position of the minimum does not depend on $w$, and the new action is again $w$ times an expression without $m$, $\lambda$ or $\gamma$. After $j$ steps, with $w_j=w(3^j)$, the coefficients thus obey
\begin{equation}
\kappa_i^{(j+1)}=3^{4-d_i}\,\kappa_i^{(j)}+s_i+O\Big(\frac1{w_j}\Big).
\label{eq:kapparec}
\end{equation}
The source $s_i$ comes from terms of lower dimension. For $d_i=6$ only the Yang--Mills term contributes, and $s_i$ is a pure number, fixed by the blocking rule. For $d_i>6$ the source also contains coefficients of lower dimension. These converge by the same argument, but more slowly, and so they set the rate. Hence every $\kappa_i^{(j)}$ approaches a fixed value $\kappa_i^*$, for $d_i=6$ simply $s_i/(1-3^{-2})$, and
\begin{equation}
\kappa_i^{(j)}-\kappa_i^*=O(3^{-2j})+O\Big(\frac1{w_j}\Big).
\label{eq:kappaconv}
\end{equation}
The fixed values depend on the blocking rule, but not on $m$, $\lambda$ or $\gamma$. The bare values are forgotten at the rate $3^{-2}=\frac19$ per step. We have checked this rate numerically for free fields.

How much do the irrelevant terms change the coupling on the way? At tree level not at all, by (\ref{eq:rescale}). In a loop two of the fields in $w\kappa_iO_i$ are contracted. The propagator is proportional to $1/w$ and cancels the factor $w$, so the change of $w$ is of order $\kappa_i$. With numbers $a_i$ that depend only on the blocking rule we obtain, to first order in the differences,
\begin{equation}
w_{j+1}=w_j-h\log3+\sum_ia_i\big(\kappa_i^{(j)}-\kappa_i^*\big)+O\Big(\frac1{w_j}\Big).
\label{eq:wrec}
\end{equation}
At the fixed values every step changes $w$ by the same amount. This is the universal one-loop value, whatever the $\kappa_i^*$ are: over many steps the loop integral is a logarithm of the ratio of the largest to the smallest momentum, and its coefficient comes from momenta far below the cutoff, where only the Yang--Mills term matters.

Now we add up the steps. The differences in (\ref{eq:wrec}) that remember the bare action decrease like $3^{-2j}$, and $\sum_j3^{-2j}=\frac98$. In total they shift $w$ by a number that stays bounded as $m\to\infty$. The terms of order $1/w_j$ add up to $O(\log m)$, because $w_j$ decreases by nearly equal amounts from $\frac m4$. This is the origin of the correction in (\ref{eq:flow}). Equations~(\ref{eq:kapparec})--(\ref{eq:wrec}) are the leading orders of an expansion in $1/w$. The analysis of the full amplitude bounds the remainder and shows that its effect on $w$, added up over all steps, does not change (\ref{eq:flow}).

Power counting applies to weak fields. Strong fields are rare: a plaquette angle $\theta$ costs a factor of about $e^{-w\theta^2/2}$. Angles larger than $w^{-1/2}$ times a suitable power of $\log w$ are therefore suppressed more strongly than any power of $1/w$, and their contributions are bounded separately. The thin vortices are an exception, because their weight per face does not decrease with $m$ (Sec.~\ref{sec:vort}). This is why we stay near $\lambda_0$, where they are rare.

\subsection{The physical scale and the limit}
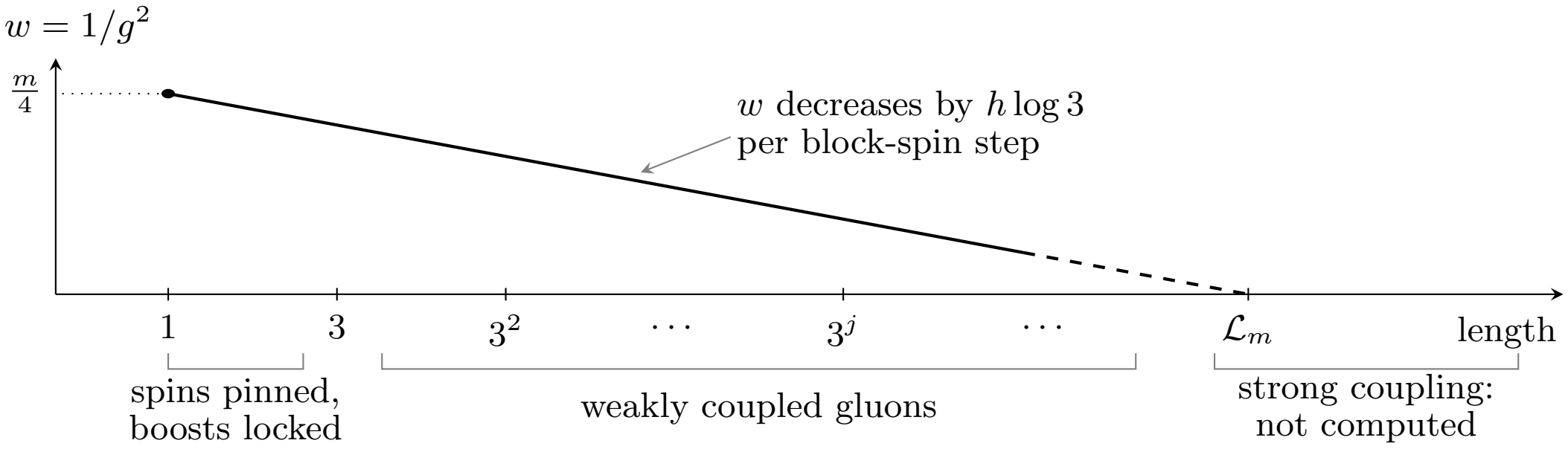
\begin{figure}[t]
\centering
\begin{tikzpicture}[>=stealth,yscale=0.70]
\draw[->] (0,0) -- (13.4,0);
\node[below] at (12.9,-0.12) {\small length};
\draw[->] (0,0) -- (0,3.0);
\node[above] at (0.2,3.0) {\small $w=1/g^2$};
\foreach \x/\lab in {1.0/1,2.5/3,4.0/3^2,7.0/3^j}
  {\draw (\x,0.08) -- (\x,-0.08); \node[below] at (\x,-0.1) {\small $\lab$};}
\node[below] at (5.5,-0.16) {\small $\cdots$};
\node[below] at (8.8,-0.16) {\small $\cdots$};
\draw (10.6,0.08) -- (10.6,-0.08); \node[below] at (10.6,-0.1) {\small $\mathcal L_m$};
\draw[thick] (1.0,2.55) -- (8.6,0.53);
\draw[thick,dashed] (8.6,0.53) -- (10.6,0.0);
\fill (1.0,2.55) circle (1.7pt);
\draw[dotted] (1.0,2.55) -- (0,2.55);
\node[left] at (0,2.55) {\small $\frac m4$};
\node[align=left] at (7.6,2.15) {\small $w$ decreases by $h\log3$\\[-1pt] \small per block-spin step};
\draw[->,gray] (6.0,2.0) -- (5.2,1.55);
\draw[gray] (1.0,-0.75) -- (1.0,-0.95) -- (2.2,-0.95) -- (2.2,-0.75);
\node[align=center] at (1.6,-1.45) {\small spins pinned,\\[-1pt] \small boosts locked};
\draw[gray] (2.9,-0.75) -- (2.9,-0.95) -- (9.6,-0.95) -- (9.6,-0.75);
\node[align=center] at (6.25,-1.45) {\small weakly coupled gluons};
\draw[gray] (10.3,-0.75) -- (10.3,-0.95) -- (13.0,-0.95) -- (13.0,-0.75);
\node[align=center] at (11.65,-1.45) {\small strong coupling:\\[-1pt] \small not computed};
\end{tikzpicture}
\caption{Scales of the condensed stack, on a logarithmic length axis in lattice units; after $j$ block-spin steps the lattice spacing is $3^j$. The inverse squared coupling $w$ of the effective gauge theory starts near $m/4$, where $3m+1$ is the cap on the Casimir of a stack. While $w$ is large it decreases by $h\log3$ per block-spin step, with $h=\frac{11}{12\pi^2}$. Extrapolated linearly (dashed), $w$ would vanish near the physical unit of length $\mathcal L_m=e^{3\pi^2m/11+O(\log m)}$, where the coupling is expected to become strong.}
\label{fig:scales}
\end{figure}

The flow fixes the physical scale. Extrapolated linearly, (\ref{eq:flow}) would bring $w$ to zero at the length $e^{m/(4h)}$, up to powers of $m$. A sharper statement holds. For large $m$ and after many steps, $w(r)$ depends on $m$ and $\lambda$ only through a ratio $r/\mathcal L_m$ (Fig.~\ref{fig:scales}), with $w(r)\simeq h\log(\mathcal L_m/r)$ as long as $w$ is large. This defines, up to a constant factor, the physical unit of length $\mathcal L_m$, which also depends on $\lambda$. By (\ref{eq:flow}),
\begin{equation}
\mathcal L_m=e^{3\pi^2m/11+O(\log m)},
\label{eq:scale}
\end{equation}
since $1/(4h)=3\pi^2/11$. Raising $m$ by one, which makes room for one more spin-$\frac12$ strand, makes the lattice finer by the factor $e^{3\pi^2/11}\approx15$ in physical units. For $m=10$, i.e., $A\simeq30$ and $g_0^2\simeq0.4$, the exponential factor in (\ref{eq:scale}) is already about $5\times10^{11}$.

We take the amplitudes of periodic boxes, with the bulk free energy removed, as observables. The continuum limit then means that they converge as $m\to\infty$ at a fixed side $\ell=L/\mathcal L_m$ of the box in physical units. They do. With the pressure $p_\infty=\lim_{L\to\infty}L^{-4}\log Z(L)$ at the given $m$ and $\lambda$, i.e., minus the bulk free energy per site,
\begin{equation}
\lim_{m\to\infty}e^{-p_\infty L^4}Z(L;m,\lambda)=\mathcal Z(\ell)\qquad\text{for }L/\mathcal L_m\to\ell,
\label{eq:limit}
\end{equation}
for every $\ell>0$ and even $L$.

The reason is the loss of memory described above, an example of dimensional transmutation. Apply $j$ block-spin steps to a box of side $L=3^jN$, until $N$ sites per side are left. We keep $N$ and $\ell$ fixed while $m\to\infty$, with $N$ so large that the coupling on the last lattice is still weak. The number of steps then grows without bound. The coupling on the last lattice approaches a value that depends only on $N/\ell$, about $w\simeq h\log(N/\ell)$, and the irrelevant terms have forgotten their bare values. The effective theory on the last lattice therefore depends on $m$ and $\lambda$ only through $\ell$; the fugacity is not a parameter of the continuum theory. The steps do not change the amplitude, so the same holds for the amplitude itself, up to the bulk free energy. This covers the $m$ for which $\ell\mathcal L_m/N$ is close to a power of three. The other $m$ are compared with these by one step with a different block size.

The function $\mathcal Z(\ell)$ is the partition function of the continuum theory, with the bulk free energy removed, in a periodic box of side $\ell$. It satisfies $\mathcal Z\ge1$, and it is real analytic for all $\ell>0$. In each direction the amplitude is a sum over the levels of a transfer matrix, and every level contributes an exponential of the length. These sums stay bounded, uniformly in $m$, also for complex lengths near the real axis, so the limit is analytic as well. A closed formula for $\mathcal Z$ is not known. For small $\ell$ it describes weakly coupled gluons and the constant modes of the gauge field, with $1/g^2\simeq h\log(1/\ell)$ at the scale of the box. The continuum theory is thus asymptotically free. For large $\ell$ the coupling is expected to become strong.

\subsection{Universality}
This limit is Yang--Mills theory in the sense of universality. Two lattice theories are in the same universality class if they share the dimension, the light fields, the symmetries and the relevant couplings; their microscopic differences then disappear at long distances. The stack amplitude meets this criterion. Its boosts are always present, but the first block-spin step integrates them out. What remains is an SU(2) gauge field in four dimensions, with one marginally relevant coupling $g$. For large $m$ the boosts leave behind only the finite shift of the starting coupling and a contribution to the pressure. Neither the limit $\mathcal Z$ nor the unit $\mathcal L_m$ depends on $\gamma$ or on the normalization $c_H$ of the boost measure. Near $\lambda_0$ the thin vortices are dilute, and they too only shift the starting coupling and the pressure.

The form of the peak at $U=1$ does not matter either. Wilson's action at $\beta=m$ is $m(1-\cos\frac{\theta}2)$. In units of $w$ it differs from the action (\ref{eq:quartic}) of the condensate first in the quartic term, whose coefficient is $-\frac1{96}$ instead of $\frac1{48}$. This term is irrelevant. At tree level the block-spin steps drive both actions to the same fixed action, and at one loop both couplings run with the same $h$.

Near $\lambda_0$ the Lorentzian stack amplitude is therefore in the universality class of Euclidean SU(2) Yang--Mills theory in four dimensions, to which Wilson's lattice theory belongs. Beyond one loop this conclusion rests on the usual argument of universality, not on a comparison of the two limits. For Wilson's action a continuum limit has recently been constructed, for every simple compact gauge group, in a proof formalized in Lean \cite{OpenAI:YM}.

\section{Asymptotic freedom without fine tuning}
\label{sec:regimes}
So far the cap was $3m+1$ and the fugacity was close to $\lambda_0$. We now argue that Yang--Mills theory is not an artefact of this choice. We used three properties of the condensate: the weight of a face is sharply peaked at $U_f=\pm1$, the boosts are locked, and the thin vortices are dilute. The first two hold whenever a face carries many strands, whatever their spins, and the third for all fugacities that are not too large. Now the cap is any integer $A$, $\mathcal F_A$ is the weight (\ref{eq:Fm}) with this cap, $\langle\cdot\rangle$ is the average over the stacks at $U=1$, and $\bar n=\langle\sum_kn_k\rangle$ is the mean number of strands.

The coupling depends only on the cap. Each strand resists the field strength in proportion to its Casimir, so (\ref{eq:betaexact}) holds for every $A$ and $\lambda$. Near $E=A$ the weight $\mathcal N_E$ of all stacks with Casimir $E$ at $U=1$ grows like $e^{E/T}$, which defines the temperature $T$ of the gas. For $T\gg1$ the mean deficit below the cap is $T$. In general it is of the order of the Casimir of a single strand, so that for large $\bar n$
\begin{equation}
\beta=\frac13\Big\langle\sum_kE_kn_k\Big\rangle=\frac A3\Big[1-O\Big(\frac1{\bar n}\Big)\Big],\qquad g_0^2=\frac4\beta\simeq\frac{12}A .
\label{eq:betaA}
\end{equation}

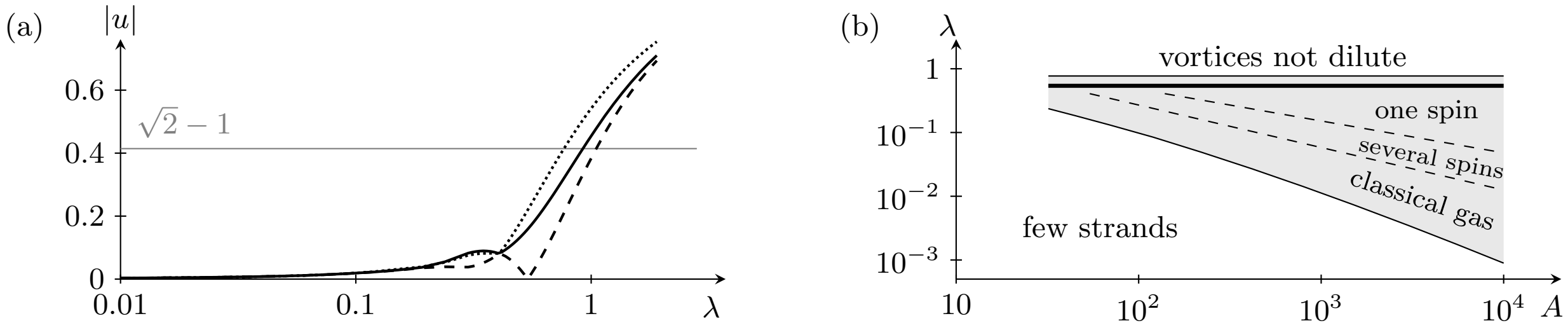
\begin{figure}[t]
\centering
\begin{tikzpicture}[>=stealth,yscale=0.78]
\node at (-1.0,3.35) {\small (a)};
\draw[->] (0,0) -- (6.3,0);
\draw[->] (0,0) -- (0,3.2);
\node[above right] at (-0.3,3.1) {\small $|u|$};
\foreach \x/\lab in {0/0.01,2.45/0.1,4.9/1} {\draw (\x,0.06) -- (\x,-0.06); \node[below] at (\x,-0.06) {\small $\lab$};}
\node[below] at (6.15,-0.08) {\small $\lambda$};
\foreach \y/\lab in {0/0,0.84/0.2,1.68/0.4,2.52/0.6} {\draw (0.06,\y) -- (-0.06,\y); \node[left] at (-0.05,\y) {\small $\lab$};}
\draw[gray] (0,1.740) -- (6.0,1.740);
\node[gray,above right] at (0.05,1.740) {\small $\sqrt2-1$};
\draw[thick] plot coordinates {(0.000,0.014) (0.241,0.015) (0.483,0.018) (0.724,0.020) (0.965,0.024) (1.206,0.028) (1.448,0.033) (1.689,0.040) (1.930,0.049) (2.171,0.061) (2.413,0.077) (2.654,0.096) (2.895,0.122) (3.136,0.156) (3.378,0.231) (3.619,0.346) (3.658,0.358) (3.697,0.367) (3.736,0.373) (3.775,0.376) (3.814,0.374) (3.853,0.369) (3.892,0.359) (3.931,0.345) (3.970,0.360) (4.009,0.393) (4.048,0.429) (4.087,0.470) (4.126,0.514) (4.165,0.563) (4.204,0.615) (4.239,0.665) (4.243,0.671) (4.282,0.730) (4.321,0.793) (4.360,0.859) (4.399,0.928) (4.438,0.999) (4.477,1.072) (4.516,1.146) (4.555,1.223) (4.594,1.300) (4.684,1.480) (4.774,1.661) (4.864,1.839) (4.954,2.011) (5.043,2.177) (5.133,2.334) (5.223,2.482) (5.313,2.621) (5.403,2.751) (5.493,2.871) (5.583,2.982)};
\draw[thick,dashed] plot coordinates {(0.000,0.014) (0.241,0.015) (0.483,0.018) (0.724,0.020) (0.965,0.024) (1.206,0.028) (1.448,0.033) (1.689,0.040) (1.930,0.049) (2.171,0.061) (2.413,0.077) (2.654,0.095) (2.895,0.119) (3.136,0.150) (3.378,0.164) (3.619,0.160) (3.658,0.169) (3.697,0.180) (3.736,0.196) (3.775,0.215) (3.814,0.238) (3.853,0.264) (3.892,0.295) (3.931,0.329) (3.970,0.328) (4.009,0.304) (4.048,0.270) (4.087,0.229) (4.126,0.180) (4.165,0.124) (4.204,0.062) (4.239,0.000) (4.243,0.007) (4.282,0.082) (4.321,0.161) (4.360,0.246) (4.399,0.335) (4.438,0.427) (4.477,0.522) (4.516,0.620) (4.555,0.720) (4.594,0.822) (4.684,1.058) (4.774,1.293) (4.864,1.522) (4.954,1.742) (5.043,1.950) (5.133,2.145) (5.223,2.326) (5.313,2.493) (5.403,2.646) (5.493,2.786) (5.583,2.913)};
\draw[thick,densely dotted] plot coordinates {(0.000,0.014) (0.241,0.015) (0.483,0.018) (0.724,0.020) (0.965,0.024) (1.206,0.028) (1.448,0.033) (1.689,0.040) (1.930,0.049) (2.171,0.061) (2.413,0.078) (2.654,0.101) (2.895,0.133) (3.136,0.163) (3.378,0.224) (3.619,0.317) (3.658,0.326) (3.697,0.334) (3.736,0.339) (3.775,0.342) (3.814,0.344) (3.853,0.344) (3.892,0.343) (3.931,0.341) (3.970,0.385) (4.009,0.453) (4.048,0.525) (4.087,0.601) (4.126,0.680) (4.165,0.761) (4.204,0.845) (4.239,0.921) (4.243,0.929) (4.282,1.014) (4.321,1.101) (4.360,1.187) (4.399,1.273) (4.438,1.359) (4.477,1.444) (4.516,1.528) (4.555,1.612) (4.594,1.694) (4.684,1.876) (4.774,2.050) (4.864,2.214) (4.954,2.367) (5.043,2.510) (5.133,2.642) (5.223,2.765) (5.313,2.878) (5.403,2.982) (5.493,3.078) (5.583,3.166)};
\begin{scope}[shift={(8.7,0)}]
\node at (-1.0,3.35) {\small (b)};
\fill[gray!18] (0.960,2.709) -- (5.7,2.709) -- plot coordinates {(5.700,0.213) (5.207,0.466) (4.707,0.716) (4.135,0.992) (3.616,1.233) (3.084,1.469) (2.551,1.693) (2.050,1.893) (1.606,2.053) (1.241,2.179) (0.960,2.273)} -- cycle;
\draw[->] (0,0) -- (6.3,0);
\draw[->] (0,0) -- (0,3.2);
\node[above right] at (-0.3,3.1) {\small $\lambda$};
\node[below] at (6.2,-0.08) {\small $A$};
\foreach \x/\lab in {0/10,1.9/10^2,3.8/10^3,5.7/10^4} {\draw (\x,0.06) -- (\x,-0.06); \node[below] at (\x,-0.06) {\small $\lab$};}
\foreach \y/\lab in {2.805/1,1.955/10^{-1},1.105/10^{-2},0.255/10^{-3}} {\draw (0.06,\y) -- (-0.06,\y); \node[left] at (-0.05,\y) {\small $\lab$};}
\draw (0.960,2.709) -- (5.7,2.709);
\draw plot coordinates {(0.960,2.273) (1.241,2.179) (1.606,2.053) (2.050,1.893) (2.551,1.693) (3.084,1.469) (3.616,1.233) (4.135,0.992) (4.707,0.716) (5.207,0.466) (5.700,0.213)};
\draw[dashed] plot coordinates {(2.172,2.473) (5.700,1.684)};
\draw[dashed] plot coordinates {(1.391,2.473) (5.700,1.188)};
\draw[very thick] (0.960,2.578) -- (5.7,2.578);
\node at (3.4,2.98) {\small vortices not dilute};
\node at (4.9,2.23) {\footnotesize one spin};
\node[rotate=-11] at (4.95,1.60) {\scriptsize several spins};
\node[rotate=-18] at (4.85,1.04) {\footnotesize classical gas};
\node at (1.5,0.7) {\small few strands};
\end{scope}
\end{tikzpicture}
\caption{Range of the gauge theory in the cap $A$ on the total Casimir $\sum_kE_kn_k$ of a stack, with $n_k$ strands of spin $k/2$ and $E_k=k(k+2)$, and the fugacity $\lambda$ per strand. (a) Ratio $u$ of the plaquette weight at holonomy $-1$ to that at $1$, in modulus, computed exactly for $A=3000$ (solid), $3001$ (dashed) and $3002$ (dotted). Horizontal line: transition of the $\mathbb Z_2$ lattice gauge theory of the plaquette signs. (b) Shaded: a face carries more than $\log A$ strands on average, and $|u|<\sqrt2-1$ for every large $A$. The lower edge is a guide, not a computed phase boundary. Dashed: smooth crossovers, $A\simeq23\lambda^{-2}$ (one spin holds about half of the Casimir) and $A\simeq14\lambda^{-3/2}$ (the most occupied spin has about five strands). Thick line: the fugacity $\lambda_0$, near which the block-spin analysis was carried out.}
\label{fig:regimes}
\end{figure}

The fugacity decides which strands fill the stack [Fig.~\ref{fig:regimes}(b)]. Below $\lambda_c$ the condensate moves to higher spins, with $k\simeq1.6\,\lambda^{-1/2}$ and $T\simeq2.7/\lambda$ for small $\lambda$. For $A\ll\lambda^{-2}$ several neighbouring spins share it. For $A\ll\lambda^{-3/2}$ there is no condensate: every single level is rarely occupied, as in a classical gas. Replacing the sum over levels by an integral, we find in this regime $T\simeq1.2\,(A/\lambda)^{2/5}$ and $\bar n\simeq0.57\,(A\lambda^{2/3})^{3/5}$. A face still carries many strands as long as $A\lambda^{2/3}\gg1$. The boosts then remain locked: every strand sees the same connection (\ref{eq:AB}) and damps the relative boosts, whose rapidities are at most of order $\bar n^{-1/2}$. They change $\beta$ by a relative amount of order $1/\bar n$.

The thin vortices are suppressed at small fugacity for a simple reason. As in (\ref{eq:parity}), a stack of Casimir $E$ carries the sign $(-1)^E$ at $U=-1$, whatever spins it contains. Hence
\begin{equation}
\mathcal F_A(\pm1)=\sum_{0<E\le A}(\pm1)^E\,\mathcal N_E,\qquad u:=\frac{\mathcal F_A(-1)}{\mathcal F_A(1)}\simeq\frac{(-1)^A}{2T}\quad\text{for small }\lambda\text{ and large }\bar n.
\label{eq:u}
\end{equation}
Neighbouring values of $E$ add up at $U=1$ and cancel at $U=-1$; the higher the temperature, the better is the cancellation. Numerically, $|u|<0.09$ for all $\lambda<\lambda_c$ and every large $A$ [Fig.~\ref{fig:regimes}(a)]. Just below $\lambda_c$, where spin 1 condenses, the ratio depends on $A$ modulo 8, and above $\lambda_c$ on $A$ modulo 3; the zero at $\lambda_0$ exists only for $A=3m+1$.

The signs of the plaquettes form a $\mathbb Z_2$ lattice gauge theory in which a face with flux has the relative weight $u$. The sign of $u$ drops out for even $L$, because the number of faces with flux is then even. This theory is self-dual at $|u|=\sqrt2-1$ \cite{Wegner:1971app}, and simulations find a single transition there \cite{Creutz:1979kf}. Below it the theory is in the phase of the point $u=0$, the topological $\mathbb Z_2$ BF theory, in which only flat $\mathbb Z_2$ connections contribute. For every large $A$ the ratio stays below $\sqrt2-1$ if $\lambda\lesssim0.77$. The $\mathbb Z_2$ part of the amplitude is therefore in the BF phase in a whole region, and not only at $\lambda_0$. The only light field is the SU(2) gauge field.

Where every face carries many strands and $|u|<\sqrt2-1$, the amplitude is thus a weakly coupled SU(2) lattice gauge theory at the lattice scale. The vortices are dilute: the smallest one has six faces and a relative weight $|u|^6<0.006$. The arguments of Sec.~\ref{sec:one} apply again: the lattice symmetries do not depend on $A$ and $\lambda$, and the higher powers of the field strength, of relative size $1/\bar n$ at the lattice scale, are irrelevant. We therefore expect the same flow, with the same one-loop coefficient $h$, and a limit in the same universality class. The unit of length is then $\exp\{\frac{\pi^2}{11}A\,[1+O(1/\bar n)]\}$ lattice spacings, up to powers of $A$. We expect this for $A\to\infty$ at any fixed $\lambda\lesssim0.77$, and also if $\lambda$ decreases as a power of $A$ more slowly than $A^{-3/2}$. In the second case the typical spin at the lattice scale grows without bound. The weak bare coupling is thus not tied to small spins. The status of this extension differs from that of Sec.~\ref{sec:cont}. The properties of the bare amplitude are derived or computed, but away from $\lambda_0$ no block-spin analysis has been done, and the continuum limit rests on universality.

Beyond the $\mathbb Z_2$ transition at large $\lambda$ the thin vortices are not dilute, and our argument does not apply. Bulk transitions may intervene there, as in SU(2) lattice gauge theories with a mixed fundamental--adjoint action \cite{Bhanot:1981eb}. At small $\lambda$ the strands become few. Pinning the plaquettes and the boosts costs phase space, a power of $A$ per site, and the weight of the stacks, exponential in $\bar n$, must pay for it. This is guaranteed for $\bar n\gg\log A$, i.e., for $A\lambda^{2/3}\gg(\log A)^{5/3}$, which holds in both cases named above. At $U=1$ the stacks with a fixed number $n$ of strands have a total weight of order $(\lambda A^{3/2})^n$. For $A\lambda^{2/3}\ll1$ almost every stack is therefore a single strand. The amplitude is then that of the root complex. The slope (\ref{eq:betaexact}) is still large, $\beta\simeq A/5$, but it no longer measures a coupling: a single strand has an oscillating weight instead of a Gaussian peak, and it does not lock all the boosts.

\section{Discussion}
\label{sec:disc}
A Lorentzian spin-foam stack with many strands on every face reduces, for weak fields, to an SU(2) lattice gauge theory with a Euclidean weight (Table~\ref{tab:dict}). Its continuum limit is in the universality class of SU(2) Yang--Mills theory near $\lambda_0$, and we expect the same in the whole region of Sec.~\ref{sec:regimes}. The candidate fixed point of \cite{Han:2026hyq} is the point of zero coupling of this gauge theory. On a fixed complex the SU(2) fluctuations freeze; this is why the point appeared in \cite{Han:2026hyq} as a theory without bulk propagation, and not as a free theory. Near $\lambda_0$ the trajectory that leaves it along $g_0^2\simeq12/A$ has the running coupling (\ref{eq:flow}) and the scale law (\ref{eq:scale}) of asymptotically free SU(2) Yang--Mills theory.

How is this regime related to gravity? The geometric variables of a spin foam are the spins, which are areas, and the boosts, which relate the Lorentz frames of neighbouring cells. Near $\lambda_0$ the Casimir of each face is pinned to its cap up to fluctuations of order one, and the frames are locked. At distances much smaller than $\mathcal L_m$ the light degrees of freedom are the gluons, i.e., the soft modes of the connection $\alpha'$ of (\ref{eq:AB}). Whether the spins or the boosts acquire correlations of their own near $\mathcal L_m$ is open.

The canonical theory puts the question of gravity in a sharper form. General relativity can be formulated on the phase space of SU(2) Yang--Mills theory; the two theories differ in their dynamics, because gravity has no background metric \cite{Ashtekar:2020xll}. In the condensate the connection $\alpha'$ follows the Yang--Mills dynamics, with the regular lattice as the background. It is open whether, and in which regime of the same amplitude, this connection acquires the dynamics of gravity. A natural candidate is the regime of large spins.

In this semiclassical regime every face carries one strand of large spin. On simplicial complexes and at fixed spins, the non-degenerate stationary points of the amplitude are Regge geometries: the spins are their areas, and the phase of the amplitude is, up to orientation signs, the Regge action \cite{Barrett:2009mw,Conrady:2008mk,Han:2011re}. The sum over the spins can be included with the pure integral formula of \cite{Han:2026eff}. On a fixed triangulation, and to second order around a flat geometry, it gives an effective action for the edge lengths. Its leading term is the Regge action, which at long wavelengths approaches the action of a massless spin-2 graviton.

The two regimes lie in different parts of the plane of $A$ and $\lambda$ [Fig.~\ref{fig:regimes}(b)]. What separates them is the number of strands on a face, and not the size of the spins alone. Many strands lock the boosts, and the weight is peaked at small field strength and does not oscillate. At large spins with a single strand per face the amplitude oscillates, as expected of a Lorentzian path integral. A single strand of large spin does not lock the boosts in the plane orthogonal to the triangle dual to its face; their rapidities are the dihedral angles of the Regge geometry. For large $A$ few strands require a fugacity that decreases at least as fast as $A^{-3/2}$, up to logarithms. Whether such a path leads to a continuum limit with propagating geometry is open.

Several questions remain within the gauge-theory regime. The limit $\mathcal Z(\ell)$ exists for all box sizes; confinement and the mass gap are questions about large $\ell$, which we have not studied. The two-loop coefficient of the flow has not been computed. Universality predicts that the limit is invariant under Euclidean rotations and that it agrees with the limit of Wilson's action, once the units of length are matched. Neither is shown here. Universality also suggests the same limit for other regular four-dimensional root complexes whose symmetry allows only one Yang--Mills coupling. The sum over root complexes is open. How the Euclidean time of the gauge theory is related to time in a Lorentzian geometry is open as well.

\begin{acknowledgments}
This work receives support from the National Science Foundation through grant PHY-2512890, and from the Center for SpaceTime and the Quantum (CSTQ). This work is also supported by the WithOut SpaceTime (WOST) project (https://withoutspacetime.org), Grant ID\# 63683 from the John Templeton Foundation (JTF). The opinions expressed in this work are those of the author(s) and do not necessarily reflect the views of the John Templeton Foundation. Large language models (Claude and GPT) were used to assist with the derivations, with their checking, and with the preparation of the manuscript. The author thanks OpenAI for access to ChatGPT through the program ChatGPT for Academic Researchers. The author takes full responsibility for the content of this manuscript.
\end{acknowledgments}

\paragraph*{Note added.}
While preparing this manuscript we became aware of \cite{Wetterich:2026pre}, which finds an asymptotically free gauge coupling in Yang--Mills pregeometry. That work studies a diffeomorphism-invariant SO(4) gauge theory coupled to vector fields, with the functional renormalization group. Our work was carried out independently. It starts from a different model, the spin-foam stacks, and uses a different method.

\appendix
\section{The plaquette weight near $U=-1$}
\label{app:peak}
Here we compute the function $\eta(\lambda)$ of (\ref{eq:flip}) and the integrated weight of a plaquette near $-1$. We need the depletion of the condensate. Let $n'=(n_k)_{k\ge2}$ be the strands in the higher levels, and let $E_{n'}=\sum_{k\ge2}E_kn_k$ be their energy. We write $E_{n'}=3[E_{n'}]+\delta_{n'}$ with $[E_{n'}]$ an integer and $\delta_{n'}\in\{0,\pm1\}$ as in Sec.~\ref{sec:cond}. These strands displace $[E_{n'}]$ strands of the condensate. The sum over the missing strands is a geometric series in $1/y$, where $y=2\lambda\,\mathrm{tr}\,U$ is the weight of one spin-$\frac12$ strand. Near $U=\pm1$ this gives \cite[Sec.~V]{Han:2026hyq}
\begin{equation}
\mathcal F_m(U)=y^m\Big[\frac{y}{y-1}\,Q(U)+O(e^{-cm})\Big],\qquad Q(U)=\sum_{n'}y^{-[E_{n'}]}\prod_{k\ge2}\big[\lambda(k+1)\chi_{k/2}(U)\big]^{n_k},
\label{eq:struct}
\end{equation}
where the sum includes $n'=0$. The bracket is the slowly varying factor left out in (\ref{eq:cond}). At $U=\pm1$ we have $y=\pm z$ and $\chi_{k/2}(\pm1)=(\pm1)^k(k+1)$. Let $q_k=\frac{(k+1)^2}4z^{-(E_k-3)/3}$ be the weight of a spin-$\frac k2$ strand relative to spin-$\frac12$ strands of the same total energy; $q_k<1$ for all $k\ge2$ when $\lambda>\lambda_c$. The ratio of the two peaks then has the form (\ref{eq:flip}) with
\begin{equation}
\eta=\frac{z-1}{z+1}\,\frac{Q_-}{Q_+},\qquad Q_\pm=Q(\pm1)=\sum_{n'}(\pm1)^{\delta_{n'}}z^{\delta_{n'}/3}\prod_{k\ge2}q_k^{n_k} .
\label{eq:eta}
\end{equation}
The factors are easy to read. Each spin-$\frac12$ strand is odd under $U\to-U$, so $m$ of them give $(-1)^m$. The weight of the missing strands alternates in sign, which turns $\sum_nz^{-n}$ into $\sum_n(-z)^{-n}$ and gives $\frac{z-1}{z+1}$. The higher levels $n'$ carry the sign $(-1)^{E_{n'}}$ of their own strands and displace $[E_{n'}]$ spin-$\frac12$ strands, so their net sign is $(-1)^{\delta_{n'}}$. A single spin-1 strand, for example, does not change sign but takes the place of three spin-$\frac12$ strands, and counts negatively.

To locate the zero of $\eta$, keep only spin-1 strands in the higher levels. One of them has $E_2=8=3\cdot3-1$, two have $16=3\cdot5+1$, and three have $24=3\cdot8$. The residues $\delta_{n'}=-1,1,0$ then repeat, and the sums in (\ref{eq:eta}) are geometric. The result is
\begin{equation}
\eta\approx\frac{z-1}{z+1}\ \frac{16z^3-36z-81}{16z^3+36z+81},
\label{eq:etaapprox}
\end{equation}
which is negative just above $\lambda_c$, tends to $1$ for $\lambda\to\infty$, and vanishes at $z\approx2.15$. The exact $\eta$ behaves in the same way, and the higher spins move the zero only in the third decimal place: the balanced fugacity is $\lambda_0\approx0.54$, as in Fig.~\ref{fig:peak}.

At $\lambda_0$ the weight vanishes at $U=-1$ itself, up to exponentially small terms, but not next to it. The relevant holonomies lie within an angle of order $m^{-1/2}$ from $-1$, and there the relative weight is of order $1/m$. Integrating over the two peaks with the Haar measure, we find for the weights $\mathcal W_\pm=\int_{\pm\mathrm{tr}U>0}\mathcal F_m(U)\,dU$ of a plaquette near $\pm1$
\begin{equation}
\frac{\mathcal W_-}{\mathcal W_+}=(-1)^m\,\frac{(z-1)\,\langle\delta\rangle_{\lambda_0}}{2(z+1)\,m}+O(m^{-2})\quad\text{at }\lambda=\lambda_0,\qquad\frac{\mathcal W_-}{\mathcal W_+}=(-1)^m\eta+O(1/m)\quad\text{in general},
\label{eq:vortex}
\end{equation}
where $\langle\delta\rangle_{\lambda_0}\approx0.011$ is the mean residue of Sec.~\ref{sec:cond} at $\lambda_0$. The coefficient of $1/m$ is thus small, about $0.002$, but it does not vanish. Numerically the next term is about $0.9/m^2$, so the $1/m$ law sets in only for $m$ above a few hundred.

\section{Boosts at a corner and at a site}
\label{app:boosts}
In this appendix we derive the quadratic form (\ref{eq:Qx}) of the boosts and the shift of $w$ by $-\frac1{72}$ quoted in Sec.~\ref{sec:cont}. We first look at one corner of a face, then collect the corners at one site, and finally integrate over the boosts.

\subsection{One corner}
Consider a corner with the rapidities $X=X_{\rm in}$ and $X'=X_{\rm out}$, and let $\xi=X'-X$. The corner element is $G=e^{-X\cdot\sigma/2}e^{X'\cdot\sigma/2}$, and in $D_k$ it is represented by $D_k(G)=e^{-\mathrm iX\cdot K}e^{\mathrm iX'\cdot K}$. We expand to second order in the rapidities and split the product of the two linear terms into its symmetric and its antisymmetric part:
\begin{align}
D_k(G)&=1+\mathrm i\,\xi\cdot K-\tfrac12(X\cdot K)^2-\tfrac12(X'\cdot K)^2+(X\cdot K)(X'\cdot K)+\dots\nonumber\\
&=1+\mathrm i\,\xi\cdot K-\tfrac12(\xi\cdot K)^2+\tfrac12[X\cdot K,X'\cdot K]+\dots\,.
\label{eq:appG}
\end{align}
The commutator of two boost generators is a rotation generator, $[K_a,K_b]=-\mathrm i\epsilon_{abc}J_c$. The last term is therefore $-\frac{\mathrm i}2(X\times X')\cdot J$: two boosts in different directions leave a rotation.

A strand sees the projection $P_kD_k(G)P_k$. We need it for spin $\frac12$, where $J=\sigma/2$. By (\ref{eq:WE}) the linear term becomes $\mathrm i\gamma\,\xi\cdot J$. The symmetric product $(\xi\cdot K)^2$ becomes a multiple of the identity, because a symmetric traceless tensor has no matrix elements between states of spin $\frac12$. The multiple is $\frac13(\frac32+\frac94\gamma^2)|\xi|^2$ by (\ref{eq:WE}) with $k=1$ and $\rho_1=3\gamma$. Hence
\begin{equation}
P_1D_1(G)P_1=1+\mathrm i\gamma\,\xi\cdot J-\frac{\mathrm i}2(X\times X')\cdot J-\Big(\frac14+\frac38\gamma^2\Big)|\xi|^2+\dots\,.
\label{eq:appP}
\end{equation}

Which part of this can be absorbed into the links? The two ends of a link can absorb one rotation each, $U_l\to e^{\mathrm i\gamma X_l^{\rm tail}\cdot\sigma/2}\,U_l\,e^{-\mathrm i\gamma X_l^{\rm head}\cdot\sigma/2}$. To leading order this is (\ref{eq:AB}), and the new link variable is again Haar distributed. At the corner this removes a factor $e^{-\mathrm i\gamma X\cdot J}$ on the left and a factor $e^{\mathrm i\gamma X'\cdot J}$ on the right. We therefore write the projection as
\begin{equation}
P_1D_1(G)P_1=e^{-d}\,e^{-\mathrm i\gamma X\cdot J}\,e^{\mathrm i\varphi\cdot J}\,e^{\mathrm i\gamma X'\cdot J}+\dots,
\label{eq:appform}
\end{equation}
with a damping $d$ and a remaining rotation vector $\varphi$, both of second order. To find them, we expand the right-hand side. With $[X\cdot J,X'\cdot J]=\mathrm i(X\times X')\cdot J$ and $(\xi\cdot J)^2=\frac14|\xi|^2$ it is
\begin{equation}
1-d+\mathrm i\gamma\,\xi\cdot J+\mathrm i\varphi\cdot J+\frac{\mathrm i\gamma^2}2(X\times X')\cdot J-\frac{\gamma^2}8|\xi|^2+\dots\,.
\label{eq:appR}
\end{equation}
Comparing the coefficients of $J$ and of the identity in (\ref{eq:appP}) and (\ref{eq:appR}), we find
\begin{equation}
\varphi=-\frac{1+\gamma^2}2\,X_{\rm in}\times X_{\rm out},\qquad d=\frac{1+\gamma^2}4\,|X_{\rm out}-X_{\rm in}|^2 .
\label{eq:corner}
\end{equation}
The damping agrees with (\ref{eq:C1}). In the rotation $\varphi$ the $1$ comes from the commutator of the two boosts, and the $\gamma^2$ from the commutator of the two rotations that are absorbed into the links. The rotation $\varphi$ itself cannot be absorbed.

\subsection{The quadratic form at a site}
We now derive (\ref{eq:Qx}). By (\ref{eq:faceexp}) a strand of spin $\frac k2$ contributes $\frac1{12}(k+2)(1+\gamma^2)|X_{\rm out}-X_{\rm in}|^2$ to $-\log$ of the weight at every corner of its face. For $k=1$ this is the $d$ of (\ref{eq:corner}). For general $k$ it follows from the trace in (\ref{eq:WE}). At one corner $-\frac12(\xi\cdot K)^2$ gives $-\frac16(\frac{k+2}2+\frac{\rho_k^2}4)|\xi|^2$ with $\rho_k=\gamma(k+2)$. The part $-\frac{E_k}{24}\gamma^2|\xi|^2$ of it belongs to the square of the total rotation in (\ref{eq:faceexp}), and $-\frac1{12}(k+2)(1+\gamma^2)|\xi|^2$ is left. The weights of the strands in a stack multiply, so their contributions add up, which gives the factor $\sum_k(k+2)n_k$. The sum over the stacks replaces this factor by its mean, because $-\log\langle e^{-q}\rangle=\langle q\rangle$ up to terms of second order in a small quantity $q$. Every corner of a face lies at one site, so the corners of all faces can be collected site by site. This gives the first part of $\mathcal Q_x$. The second part comes from the measure $d\mu_H(X)$ of the boosts, because $(\sinh|X|/|X|)^2\simeq1+\frac13|X|^2\simeq e^{|X|^2/3}$ for small $X$.

In the condensate $\langle\sum_k(k+2)n_k\rangle_{m,\lambda}=3m+O(1)$. For large $m$ the measure term is then negligible, and
\begin{equation}
\mathcal Q_x\simeq\frac{(1+\gamma^2)m}4\sum_{\text{corners at }x}|X_{\rm out}-X_{\rm in}|^2 .
\label{eq:appQ}
\end{equation}
To find the independent modes, let $X_{\pm\mu}$ be the rapidity of the incidence $(x,\pm\mu)$, and let $\bar X_\mu=\frac12(X_{+\mu}+X_{-\mu})$ and $Y_\mu=X_{+\mu}-X_{-\mu}$ be the mean and the difference of two opposite ones. Then $X_{\pm\mu}=\bar X_\mu\pm\frac12Y_\mu$. The four corners in the $\mu\nu$ plane join $X_{+\mu}$ and $X_{-\mu}$ to $X_{+\nu}$ and $X_{-\nu}$. In their sum the mixed terms cancel:
\begin{equation}
\sum_{\epsilon,\epsilon'=\pm1}\Big|\bar X_\mu-\bar X_\nu+\tfrac12(\epsilon Y_\mu-\epsilon'Y_\nu)\Big|^2=4\big|\bar X_\mu-\bar X_\nu\big|^2+|Y_\mu|^2+|Y_\nu|^2 .
\label{eq:appfour}
\end{equation}
Summing over the six planes, and noting that every direction lies in three of them, we obtain
\begin{equation}
\mathcal Q_x\simeq\frac{(1+\gamma^2)m}4\Big[4\sum_{\mu<\nu}\big|\bar X_\mu-\bar X_\nu\big|^2+3\sum_\mu|Y_\mu|^2\Big].
\label{eq:modes}
\end{equation}
The differences $Y_\mu$ thus decouple from the means and from each other. In the weight $e^{-\mathcal Q_x}$ every component of every $Y_\mu$ is an independent Gaussian variable with mean zero and variance $\frac2{3(1+\gamma^2)m}$. Fixing one rapidity to zero does not change this, because (\ref{eq:modes}) depends only on differences of rapidities.

\subsection{The shift of the coupling}
The additional rotations $\varphi_j$ at the corners $v_j$ change the total rotation around a face from $\theta_f$ to $\theta_f+\sum_j\varphi_j$, where $\theta_f$ now belongs to $\alpha'$. For large $m$ the action of the face is therefore $\frac m8|\theta_f+\sum_j\varphi_j|^2$, apart from the damping. It contains the coupling $\frac m4\,\theta_f\cdot\sum_j\varphi_j$ between the boosts and the field strength. For a slowly varying field, $\theta_f$ is nearly the same on the four faces in the $\mu\nu$ plane that meet at the site $x$, and we can collect their corners at $x$. With the orientation of Sec.~\ref{sec:amp} the pairs (in, out) at these corners are $(+\nu,+\mu)$, $(-\mu,+\nu)$, $(-\nu,-\mu)$ and $(+\mu,-\nu)$. The sum of the cross products is
\begin{equation}
X_{+\nu}\times X_{+\mu}+X_{-\mu}\times X_{+\nu}+X_{-\nu}\times X_{-\mu}+X_{+\mu}\times X_{-\nu}=-\,Y_\mu\times Y_\nu .
\label{eq:appcross}
\end{equation}
With (\ref{eq:corner}) the coupling per site and plane is thus
\begin{equation}
\mathcal V_{\mu\nu}=\frac{m(1+\gamma^2)}8\,\theta_f\cdot(Y_\mu\times Y_\nu).
\label{eq:appcoup}
\end{equation}

We integrate over the boosts. We hold the field strength $\theta_f$ fixed and average over the $Y_\mu$. The mean of $\mathcal V_{\mu\nu}$ vanishes:
\begin{equation}
\langle\mathcal V_{\mu\nu}\rangle=\frac{m(1+\gamma^2)}8\,\theta_f\cdot\langle Y_\mu\times Y_\nu\rangle=\frac{m(1+\gamma^2)}8\,\theta_f\cdot\big(\langle Y_\mu\rangle\times\langle Y_\nu\rangle\big)=0 .
\label{eq:meanV}
\end{equation}
The second equality holds because $Y_\mu$ and $Y_\nu$ are independent for $\mu\neq\nu$, and the last one because each of them has mean zero. One can also see it from a symmetry. $\mathcal V_{\mu\nu}$ is linear in $Y_\mu$, and $Y_\mu$ and $-Y_\mu$ have the same weight in $e^{-\mathcal Q_x}$, so the values $\mathcal V_{\mu\nu}$ and $-\mathcal V_{\mu\nu}$ are equally likely. There is thus no term linear in the field strength. This is what one expects, because the boosts have no preferred direction to which $\theta_f$ could couple. The first effect is of second order. To this order $\langle e^{-\mathcal V_{\mu\nu}}\rangle\simeq e^{\frac12\langle\mathcal V_{\mu\nu}^2\rangle}$. Let $\theta_f$ point along the third axis. Then $\theta_f\cdot(Y_\mu\times Y_\nu)=|\theta_f|(Y_\mu^1Y_\nu^2-Y_\mu^2Y_\nu^1)$, and the mean of its square is $2|\theta_f|^2$ times the square of the variance. Couplings in different planes do not mix, because each $Y_\mu$ has mean zero. There is one face per site and plane, so the action per face changes by
\begin{equation}
-\frac12\langle\mathcal V_{\mu\nu}^2\rangle=-\frac12\Big[\frac{m(1+\gamma^2)}8\Big]^2\cdot2\Big[\frac2{3(1+\gamma^2)m}\Big]^2|\theta_f|^2=-\frac12\cdot\frac1{72}\,|\theta_f|^2 .
\label{eq:shift}
\end{equation}
Compared with the action $\frac w2|\theta_f|^2$ this lowers $w$ by $\frac1{72}$. The factors $(1+\gamma^2)m$ have cancelled, so for large $m$ the shift does not depend on $\gamma$.

No other boost term contributes at this order. On a spin-$\frac12$ strand every corner is exactly a damping factor times a rotation, so the field strength enters only through the total rotation around the face. The strands of higher spin, the measure and the higher orders in the rapidities give corrections that are smaller by a factor of order $1/m$.

\bibliography{stack_continuum_v3}

\begin{thebibliography}{25}%
\makeatletter
\providecommand \@ifxundefined [1]{%
 \@ifx{#1\undefined}
}%
\providecommand \@ifnum [1]{%
 \ifnum #1\expandafter \@firstoftwo
 \else \expandafter \@secondoftwo
 \fi
}%
\providecommand \@ifx [1]{%
 \ifx #1\expandafter \@firstoftwo
 \else \expandafter \@secondoftwo
 \fi
}%
\providecommand \natexlab [1]{#1}%
\providecommand \enquote  [1]{``#1''}%
\providecommand \bibnamefont  [1]{#1}%
\providecommand \bibfnamefont [1]{#1}%
\providecommand \citenamefont [1]{#1}%
\providecommand \href@noop [0]{\@secondoftwo}%
\providecommand \href [0]{\begingroup \@sanitize@url \@href}%
\providecommand \@href[1]{\@@startlink{#1}\@@href}%
\providecommand \@@href[1]{\endgroup#1\@@endlink}%
\providecommand \@sanitize@url [0]{\catcode `\\12\catcode `\$12\catcode
  `\&12\catcode `\#12\catcode `\^12\catcode `\_12\catcode `\%12\relax}%
\providecommand \@@startlink[1]{}%
\providecommand \@@endlink[0]{}%
\providecommand \url  [0]{\begingroup\@sanitize@url \@url }%
\providecommand \@url [1]{\endgroup\@href {#1}{\urlprefix }}%
\providecommand \urlprefix  [0]{URL }%
\providecommand \Eprint [0]{\href }%
\providecommand \doibase [0]{https://doi.org/}%
\providecommand \selectlanguage [0]{\@gobble}%
\providecommand \bibinfo  [0]{\@secondoftwo}%
\providecommand \bibfield  [0]{\@secondoftwo}%
\providecommand \translation [1]{[#1]}%
\providecommand \BibitemOpen [0]{}%
\providecommand \bibitemStop [0]{}%
\providecommand \bibitemNoStop [0]{.\EOS\space}%
\providecommand \EOS [0]{\spacefactor3000\relax}%
\providecommand \BibitemShut  [1]{\csname bibitem#1\endcsname}%
\let\auto@bib@innerbib\@empty
\bibitem [{\citenamefont {Perez}(2013)}]{Perez:2012wv}%
  \BibitemOpen
  \bibfield  {author} {\bibinfo {author} {\bibfnamefont {A.}~\bibnamefont
  {Perez}},\ }\bibfield  {title} {\bibinfo {title} {{The Spin Foam Approach to
  Quantum Gravity}},\ }\href {https://doi.org/10.12942/lrr-2013-3} {\bibfield
  {journal} {\bibinfo  {journal} {Living Rev. Rel.}\ }\textbf {\bibinfo
  {volume} {16}},\ \bibinfo {pages} {3} (\bibinfo {year} {2013})},\ \Eprint
  {https://arxiv.org/abs/1205.2019} {arXiv:1205.2019} \BibitemShut {NoStop}%
\bibitem [{\citenamefont {Engle}\ \emph {et~al.}(2008)\citenamefont {Engle},
  \citenamefont {Livine}, \citenamefont {Pereira},\ and\ \citenamefont
  {Rovelli}}]{Engle:2007wy}%
  \BibitemOpen
  \bibfield  {author} {\bibinfo {author} {\bibfnamefont {J.}~\bibnamefont
  {Engle}}, \bibinfo {author} {\bibfnamefont {E.}~\bibnamefont {Livine}},
  \bibinfo {author} {\bibfnamefont {R.}~\bibnamefont {Pereira}},\ and\ \bibinfo
  {author} {\bibfnamefont {C.}~\bibnamefont {Rovelli}},\ }\bibfield  {title}
  {\bibinfo {title} {{LQG vertex with finite Immirzi parameter}},\ }\href
  {https://doi.org/10.1016/j.nuclphysb.2008.02.018} {\bibfield  {journal}
  {\bibinfo  {journal} {Nucl. Phys. B}\ }\textbf {\bibinfo {volume} {799}},\
  \bibinfo {pages} {136} (\bibinfo {year} {2008})},\ \Eprint
  {https://arxiv.org/abs/0711.0146} {arXiv:0711.0146} \BibitemShut {NoStop}%
\bibitem [{\citenamefont {Freidel}\ and\ \citenamefont
  {Krasnov}(2008)}]{Freidel:2007py}%
  \BibitemOpen
  \bibfield  {author} {\bibinfo {author} {\bibfnamefont {L.}~\bibnamefont
  {Freidel}}\ and\ \bibinfo {author} {\bibfnamefont {K.}~\bibnamefont
  {Krasnov}},\ }\bibfield  {title} {\bibinfo {title} {{A New Spin Foam Model
  for 4d Gravity}},\ }\href {https://doi.org/10.1088/0264-9381/25/12/125018}
  {\bibfield  {journal} {\bibinfo  {journal} {Class. Quant. Grav.}\ }\textbf
  {\bibinfo {volume} {25}},\ \bibinfo {pages} {125018} (\bibinfo {year}
  {2008})},\ \Eprint {https://arxiv.org/abs/0708.1595} {arXiv:0708.1595}
  \BibitemShut {NoStop}%
\bibitem [{\citenamefont {Dittrich}(2017)}]{Dittrich:2014ala}%
  \BibitemOpen
  \bibfield  {author} {\bibinfo {author} {\bibfnamefont {B.}~\bibnamefont
  {Dittrich}},\ }\bibfield  {title} {\bibinfo {title} {{The continuum limit of
  loop quantum gravity -- a framework for solving the theory}},\ }in\ \href
  {https://doi.org/10.1142/9789813220003_0006} {\emph {\bibinfo {booktitle}
  {Loop Quantum Gravity: The First 30 Years}}},\ \bibinfo {editor} {edited by\
  \bibinfo {editor} {\bibfnamefont {A.}~\bibnamefont {Ashtekar}}\ and\ \bibinfo
  {editor} {\bibfnamefont {J.}~\bibnamefont {Pullin}}}\ (\bibinfo  {publisher}
  {World Scientific},\ \bibinfo {year} {2017})\ pp.\ \bibinfo {pages}
  {153--179},\ \Eprint {https://arxiv.org/abs/1409.1450} {arXiv:1409.1450}
  \BibitemShut {NoStop}%
\bibitem [{\citenamefont {Bahr}\ \emph {et~al.}(2013)\citenamefont {Bahr},
  \citenamefont {Dittrich}, \citenamefont {Hellmann},\ and\ \citenamefont
  {Kami{\'n}ski}}]{Bahr:2012qj}%
  \BibitemOpen
  \bibfield  {author} {\bibinfo {author} {\bibfnamefont {B.}~\bibnamefont
  {Bahr}}, \bibinfo {author} {\bibfnamefont {B.}~\bibnamefont {Dittrich}},
  \bibinfo {author} {\bibfnamefont {F.}~\bibnamefont {Hellmann}},\ and\
  \bibinfo {author} {\bibfnamefont {W.}~\bibnamefont {Kami{\'n}ski}},\
  }\bibfield  {title} {\bibinfo {title} {{Holonomy Spin Foam Models: Definition
  and Coarse Graining}},\ }\href {https://doi.org/10.1103/PhysRevD.87.044048}
  {\bibfield  {journal} {\bibinfo  {journal} {Phys. Rev. D}\ }\textbf {\bibinfo
  {volume} {87}},\ \bibinfo {pages} {044048} (\bibinfo {year} {2013})},\
  \Eprint {https://arxiv.org/abs/1208.3388} {arXiv:1208.3388} \BibitemShut
  {NoStop}%
\bibitem [{\citenamefont {Bahr}\ and\ \citenamefont
  {Steinhaus}(2016)}]{Bahr:2016hwc}%
  \BibitemOpen
  \bibfield  {author} {\bibinfo {author} {\bibfnamefont {B.}~\bibnamefont
  {Bahr}}\ and\ \bibinfo {author} {\bibfnamefont {S.}~\bibnamefont
  {Steinhaus}},\ }\bibfield  {title} {\bibinfo {title} {{Numerical evidence for
  a phase transition in 4d spin foam quantum gravity}},\ }\href
  {https://doi.org/10.1103/PhysRevLett.117.141302} {\bibfield  {journal}
  {\bibinfo  {journal} {Phys. Rev. Lett.}\ }\textbf {\bibinfo {volume} {117}},\
  \bibinfo {pages} {141302} (\bibinfo {year} {2016})},\ \Eprint
  {https://arxiv.org/abs/1605.07649} {arXiv:1605.07649} \BibitemShut {NoStop}%
\bibitem [{\citenamefont {Han}(2026{\natexlab{a}})}]{Han:2026hyq}%
  \BibitemOpen
  \bibfield  {author} {\bibinfo {author} {\bibfnamefont {M.}~\bibnamefont
  {Han}},\ }\bibfield  {title} {\bibinfo {title} {{Ultraviolet fixed point in
  covariant loop quantum gravity}},\ }\href {https://doi.org/10.1103/d8s7-jqfl}
  {\bibfield  {journal} {\bibinfo  {journal} {Phys. Rev. D}\ }\textbf {\bibinfo
  {volume} {114}},\ \bibinfo {pages} {044040} (\bibinfo {year}
  {2026}{\natexlab{a}})},\ \Eprint {https://arxiv.org/abs/2602.18665}
  {arXiv:2602.18665} \BibitemShut {NoStop}%
\bibitem [{\citenamefont {Han}()}]{Han:Z2}%
  \BibitemOpen
  \bibfield  {author} {\bibinfo {author} {\bibfnamefont {M.}~\bibnamefont
  {Han}},\ }\bibfield  {title} {\bibinfo {title} {{Quantum gravity and
  $\mathbb{Z}_2$ gauge theory}},\ }\bibinfo {note} {to appear}\BibitemShut
  {NoStop}%
\bibitem [{\citenamefont {Wilson}\ and\ \citenamefont
  {Kogut}(1974)}]{Wilson:1973jj}%
  \BibitemOpen
  \bibfield  {author} {\bibinfo {author} {\bibfnamefont {K.~G.}\ \bibnamefont
  {Wilson}}\ and\ \bibinfo {author} {\bibfnamefont {J.~B.}\ \bibnamefont
  {Kogut}},\ }\bibfield  {title} {\bibinfo {title} {{The Renormalization group
  and the epsilon expansion}},\ }\href
  {https://doi.org/10.1016/0370-1573(74)90023-4} {\bibfield  {journal}
  {\bibinfo  {journal} {Phys. Rept.}\ }\textbf {\bibinfo {volume} {12}},\
  \bibinfo {pages} {75} (\bibinfo {year} {1974})}\BibitemShut {NoStop}%
\bibitem [{\citenamefont {Gross}\ and\ \citenamefont
  {Wilczek}(1973)}]{Gross:1973id}%
  \BibitemOpen
  \bibfield  {author} {\bibinfo {author} {\bibfnamefont {D.~J.}\ \bibnamefont
  {Gross}}\ and\ \bibinfo {author} {\bibfnamefont {F.}~\bibnamefont
  {Wilczek}},\ }\bibfield  {title} {\bibinfo {title} {{Ultraviolet Behavior of
  Nonabelian Gauge Theories}},\ }\href
  {https://doi.org/10.1103/PhysRevLett.30.1343} {\bibfield  {journal} {\bibinfo
   {journal} {Phys. Rev. Lett.}\ }\textbf {\bibinfo {volume} {30}},\ \bibinfo
  {pages} {1343} (\bibinfo {year} {1973})}\BibitemShut {NoStop}%
\bibitem [{\citenamefont {Politzer}(1973)}]{Politzer:1973fx}%
  \BibitemOpen
  \bibfield  {author} {\bibinfo {author} {\bibfnamefont {H.~D.}\ \bibnamefont
  {Politzer}},\ }\bibfield  {title} {\bibinfo {title} {{Reliable Perturbative
  Results for Strong Interactions?}},\ }\href
  {https://doi.org/10.1103/PhysRevLett.30.1346} {\bibfield  {journal} {\bibinfo
   {journal} {Phys. Rev. Lett.}\ }\textbf {\bibinfo {volume} {30}},\ \bibinfo
  {pages} {1346} (\bibinfo {year} {1973})}\BibitemShut {NoStop}%
\bibitem [{\citenamefont {Wilson}(1974)}]{Wilson:1974sk}%
  \BibitemOpen
  \bibfield  {author} {\bibinfo {author} {\bibfnamefont {K.~G.}\ \bibnamefont
  {Wilson}},\ }\bibfield  {title} {\bibinfo {title} {{Confinement of Quarks}},\
  }\href {https://doi.org/10.1103/PhysRevD.10.2445} {\bibfield  {journal}
  {\bibinfo  {journal} {Phys. Rev. D}\ }\textbf {\bibinfo {volume} {10}},\
  \bibinfo {pages} {2445} (\bibinfo {year} {1974})}\BibitemShut {NoStop}%
\bibitem [{\citenamefont {Han}(2026{\natexlab{b}})}]{Han:2026eff}%
  \BibitemOpen
  \bibfield  {author} {\bibinfo {author} {\bibfnamefont {M.}~\bibnamefont
  {Han}},\ }\href@noop {} {\bibinfo {title} {{Pure integral formula of spinfoam
  amplitude and curvature corrections in effective theory}}} (\bibinfo {year}
  {2026}{\natexlab{b}}),\ \Eprint {https://arxiv.org/abs/2611.25033}
  {arXiv:2611.25033 [gr-qc]} \BibitemShut {NoStop}%
\bibitem [{\citenamefont {Kami{\'n}ski}(2010)}]{Kaminski:2010qb}%
  \BibitemOpen
  \bibfield  {author} {\bibinfo {author} {\bibfnamefont {W.}~\bibnamefont
  {Kami{\'n}ski}},\ }\href@noop {} {\bibinfo {title} {{All 3-edge-connected
  relativistic BC and EPRL spin-networks are integrable}}} (\bibinfo {year}
  {2010}),\ \Eprint {https://arxiv.org/abs/1010.5384} {arXiv:1010.5384 [gr-qc]}
  \BibitemShut {NoStop}%
\bibitem [{\citenamefont {Ba{\l}aban}(1987)}]{Balaban:1985yy}%
  \BibitemOpen
  \bibfield  {author} {\bibinfo {author} {\bibfnamefont {T.}~\bibnamefont
  {Ba{\l}aban}},\ }\bibfield  {title} {\bibinfo {title} {{Renormalization group
  approach to lattice gauge field theories. I. Generation of effective actions
  in a small field approximation and a coupling constant renormalization in
  four dimensions}},\ }\href {https://doi.org/10.1007/BF01215223} {\bibfield
  {journal} {\bibinfo  {journal} {Commun. Math. Phys.}\ }\textbf {\bibinfo
  {volume} {109}},\ \bibinfo {pages} {249} (\bibinfo {year}
  {1987})}\BibitemShut {NoStop}%
\bibitem [{\citenamefont {Magnen}\ \emph {et~al.}(1993)\citenamefont {Magnen},
  \citenamefont {Rivasseau},\ and\ \citenamefont {S\'en\'eor}}]{Magnen:1992wv}%
  \BibitemOpen
  \bibfield  {author} {\bibinfo {author} {\bibfnamefont {J.}~\bibnamefont
  {Magnen}}, \bibinfo {author} {\bibfnamefont {V.}~\bibnamefont {Rivasseau}},\
  and\ \bibinfo {author} {\bibfnamefont {R.}~\bibnamefont {S\'en\'eor}},\
  }\bibfield  {title} {\bibinfo {title} {{Construction of YM(4) with an
  infrared cutoff}},\ }\href {https://doi.org/10.1007/BF02097397} {\bibfield
  {journal} {\bibinfo  {journal} {Commun. Math. Phys.}\ }\textbf {\bibinfo
  {volume} {155}},\ \bibinfo {pages} {325} (\bibinfo {year}
  {1993})}\BibitemShut {NoStop}%
\bibitem [{\citenamefont {{OpenAI}}(2026)}]{OpenAI:YM}%
  \BibitemOpen
  \bibfield  {author} {\bibinfo {author} {\bibnamefont {{OpenAI}}},\
  }\href@noop {} {\bibinfo {title} {{Wilson Yang--Mills construction}}},\
  \bibinfo {howpublished} {Lean source code,
  \href{https://github.com/yang-mills-group/OpenAI-YM-20261028}{github.com/yang-mills-group/OpenAI-YM-20261028}}
  (\bibinfo {year} {2026}),\ \bibinfo {note} {assessment by the Yang--Mills
  group at
  \href{https://github.com/yang-mills-group/YM}{github.com/yang-mills-group/YM}}\BibitemShut
  {NoStop}%
\bibitem [{\citenamefont {Wegner}(1971)}]{Wegner:1971app}%
  \BibitemOpen
  \bibfield  {author} {\bibinfo {author} {\bibfnamefont {F.~J.}\ \bibnamefont
  {Wegner}},\ }\bibfield  {title} {\bibinfo {title} {{Duality in Generalized
  Ising Models and Phase Transitions Without Local Order Parameters}},\ }\href
  {https://doi.org/10.1063/1.1665530} {\bibfield  {journal} {\bibinfo
  {journal} {J. Math. Phys.}\ }\textbf {\bibinfo {volume} {12}},\ \bibinfo
  {pages} {2259} (\bibinfo {year} {1971})}\BibitemShut {NoStop}%
\bibitem [{\citenamefont {Creutz}\ \emph {et~al.}(1979)\citenamefont {Creutz},
  \citenamefont {Jacobs},\ and\ \citenamefont {Rebbi}}]{Creutz:1979kf}%
  \BibitemOpen
  \bibfield  {author} {\bibinfo {author} {\bibfnamefont {M.}~\bibnamefont
  {Creutz}}, \bibinfo {author} {\bibfnamefont {L.}~\bibnamefont {Jacobs}},\
  and\ \bibinfo {author} {\bibfnamefont {C.}~\bibnamefont {Rebbi}},\ }\bibfield
   {title} {\bibinfo {title} {{Experiments with a Gauge Invariant Ising
  System}},\ }\href {https://doi.org/10.1103/PhysRevLett.42.1390} {\bibfield
  {journal} {\bibinfo  {journal} {Phys. Rev. Lett.}\ }\textbf {\bibinfo
  {volume} {42}},\ \bibinfo {pages} {1390} (\bibinfo {year}
  {1979})}\BibitemShut {NoStop}%
\bibitem [{\citenamefont {Bhanot}\ and\ \citenamefont
  {Creutz}(1981)}]{Bhanot:1981eb}%
  \BibitemOpen
  \bibfield  {author} {\bibinfo {author} {\bibfnamefont {G.}~\bibnamefont
  {Bhanot}}\ and\ \bibinfo {author} {\bibfnamefont {M.}~\bibnamefont
  {Creutz}},\ }\bibfield  {title} {\bibinfo {title} {{Variant Actions and Phase
  Structure in Lattice Gauge Theory}},\ }\href
  {https://doi.org/10.1103/PhysRevD.24.3212} {\bibfield  {journal} {\bibinfo
  {journal} {Phys. Rev. D}\ }\textbf {\bibinfo {volume} {24}},\ \bibinfo
  {pages} {3212} (\bibinfo {year} {1981})}\BibitemShut {NoStop}%
\bibitem [{\citenamefont {Ashtekar}\ and\ \citenamefont
  {Varadarajan}(2021)}]{Ashtekar:2020xll}%
  \BibitemOpen
  \bibfield  {author} {\bibinfo {author} {\bibfnamefont {A.}~\bibnamefont
  {Ashtekar}}\ and\ \bibinfo {author} {\bibfnamefont {M.}~\bibnamefont
  {Varadarajan}},\ }\bibfield  {title} {\bibinfo {title} {{Gravitational
  dynamics---A novel shift in the Hamiltonian paradigm}},\ }\href
  {https://doi.org/10.3390/universe7010013} {\bibfield  {journal} {\bibinfo
  {journal} {Universe}\ }\textbf {\bibinfo {volume} {7}},\ \bibinfo {pages}
  {13} (\bibinfo {year} {2021})},\ \Eprint {https://arxiv.org/abs/2012.12094}
  {arXiv:2012.12094 [gr-qc]} \BibitemShut {NoStop}%
\bibitem [{\citenamefont {Barrett}\ \emph {et~al.}(2010)\citenamefont
  {Barrett}, \citenamefont {Dowdall}, \citenamefont {Fairbairn}, \citenamefont
  {Hellmann},\ and\ \citenamefont {Pereira}}]{Barrett:2009mw}%
  \BibitemOpen
  \bibfield  {author} {\bibinfo {author} {\bibfnamefont {J.~W.}\ \bibnamefont
  {Barrett}}, \bibinfo {author} {\bibfnamefont {R.~J.}\ \bibnamefont
  {Dowdall}}, \bibinfo {author} {\bibfnamefont {W.~J.}\ \bibnamefont
  {Fairbairn}}, \bibinfo {author} {\bibfnamefont {F.}~\bibnamefont
  {Hellmann}},\ and\ \bibinfo {author} {\bibfnamefont {R.}~\bibnamefont
  {Pereira}},\ }\bibfield  {title} {\bibinfo {title} {{Lorentzian spin foam
  amplitudes: Graphical calculus and asymptotics}},\ }\href
  {https://doi.org/10.1088/0264-9381/27/16/165009} {\bibfield  {journal}
  {\bibinfo  {journal} {Class. Quant. Grav.}\ }\textbf {\bibinfo {volume}
  {27}},\ \bibinfo {pages} {165009} (\bibinfo {year} {2010})},\ \Eprint
  {https://arxiv.org/abs/0907.2440} {arXiv:0907.2440} \BibitemShut {NoStop}%
\bibitem [{\citenamefont {Conrady}\ and\ \citenamefont
  {Freidel}(2008)}]{Conrady:2008mk}%
  \BibitemOpen
  \bibfield  {author} {\bibinfo {author} {\bibfnamefont {F.}~\bibnamefont
  {Conrady}}\ and\ \bibinfo {author} {\bibfnamefont {L.}~\bibnamefont
  {Freidel}},\ }\bibfield  {title} {\bibinfo {title} {{On the semiclassical
  limit of 4d spin foam models}},\ }\href
  {https://doi.org/10.1103/PhysRevD.78.104023} {\bibfield  {journal} {\bibinfo
  {journal} {Phys. Rev. D}\ }\textbf {\bibinfo {volume} {78}},\ \bibinfo
  {pages} {104023} (\bibinfo {year} {2008})},\ \Eprint
  {https://arxiv.org/abs/0809.2280} {arXiv:0809.2280} \BibitemShut {NoStop}%
\bibitem [{\citenamefont {Han}\ and\ \citenamefont {Zhang}(2013)}]{Han:2011re}%
  \BibitemOpen
  \bibfield  {author} {\bibinfo {author} {\bibfnamefont {M.}~\bibnamefont
  {Han}}\ and\ \bibinfo {author} {\bibfnamefont {M.}~\bibnamefont {Zhang}},\
  }\bibfield  {title} {\bibinfo {title} {{Asymptotics of Spinfoam Amplitude on
  Simplicial Manifold: Lorentzian Theory}},\ }\href
  {https://doi.org/10.1088/0264-9381/30/16/165012} {\bibfield  {journal}
  {\bibinfo  {journal} {Class. Quant. Grav.}\ }\textbf {\bibinfo {volume}
  {30}},\ \bibinfo {pages} {165012} (\bibinfo {year} {2013})},\ \Eprint
  {https://arxiv.org/abs/1109.0499} {arXiv:1109.0499} \BibitemShut {NoStop}%
\bibitem [{\citenamefont {Wetterich}\ and\ \citenamefont
  {Yamada}(2026)}]{Wetterich:2026pre}%
  \BibitemOpen
  \bibfield  {author} {\bibinfo {author} {\bibfnamefont {C.}~\bibnamefont
  {Wetterich}}\ and\ \bibinfo {author} {\bibfnamefont {M.}~\bibnamefont
  {Yamada}},\ }\href@noop {} {\bibinfo {title} {{Asymptotic freedom in quantum
  pregeometry}}} (\bibinfo {year} {2026}),\ \Eprint
  {https://arxiv.org/abs/2612.36357} {arXiv:2612.36357 [hep-th]} \BibitemShut
  {NoStop}%
\end{thebibliography}%

\end{document}